\documentclass[lettersize,journal]{IEEEtran}
\usepackage{amsmath,amsfonts,amssymb}
\usepackage{xcolor}
\usepackage{colortbl}
\definecolor{pactComment}{HTML}{884E97}
\usepackage[
  indLines=true,noEnd=false,
  italicComments=false,rightComments=true,
  beginComment={$\triangleright$~},endComment={},
  beginLComment={},endLComment={},commentColor=pactComment
]{algpseudocodex}
\usepackage{algorithm}
\usepackage{array}
\usepackage{booktabs,tabularx,multirow}
\usepackage[caption=false,font=normalsize,labelfont=sf,textfont=sf]{subfig}
\usepackage{textcomp}
\usepackage{stfloats}
\usepackage{url}
\usepackage{verbatim}
\usepackage{graphicx}
\usepackage{tcolorbox}
\usepackage{cite}
\usepackage[hidelinks]{hyperref}
\usepackage{enumitem}

\newcommand{\result}[2]{\mbox{\ensuremath{#1}\,{\scriptsize\ensuremath{\pm}\,#2}}}

\newcommand{\PACTHeader}[2]{%
  \multirow[c]{#1}{*}[-\dimexpr(\aboverulesep+\cmidrulewidth+\belowrulesep)/2\relax]{#2}%
}

\newtheorem{theorem}{Theorem}
\newtheorem{proposition}{Proposition}
\makeatletter
\newcommand{\PACTTheoremAnchor}[1]{%
  \AddToHook{env/#1/begin}{%
    \Hy@MakeCurrentHref{#1.\the\numexpr\value{#1}+1\relax}%
    \hyper@anchorstart{\@currentHref}\hyper@anchorend
  }%
}
\makeatother
\PACTTheoremAnchor{theorem}
\PACTTheoremAnchor{proposition}
\makeatletter
\newcommand{\PACTAppendixAnchor}{%
  \Hy@MakeCurrentHref{appendix.\thesection}%
  \hyper@anchorstart{\@currentHref}\hyper@anchorend
}
\makeatother

\tikzset{algpxIndentLine/.style={draw=black!55,line width=0.35pt}}
\newcommand{\PACTAlgorithmSpacing}{%
  \linespread{1.2}\selectfont
  \setlength{\itemsep}{0pt}%
}

\newcommand{\PACTStep}[2]{%
  \LComment{\textcolor{black!55}{\# Step~#1: #2}}%
}
\newcommand{\PACTNote}[1]{%
  \Comment{\small\upshape #1}%
}

\newtcolorbox{jevexample}[1]{
  colback=white,
  colframe=black!50,
  colbacktitle=black!55,
  coltitle=white,
  boxrule=0.35pt,
  arc=1pt,
  left=4pt,right=4pt,top=4pt,bottom=4pt,
  fonttitle=\normalfont\small\bfseries,
  fontupper=\normalfont\small\raggedright,
  before skip=6pt,after skip=6pt,
  title={#1}
}
\tcbuselibrary{skins}
\newcounter{finding}
\newtcolorbox{finding}{enhanced, drop shadow southwest, top=2pt, bottom=2pt, left=2mm, right=2mm,
  before upper={\refstepcounter{finding}\textbf{Finding \thefinding.}\ \itshape}}

\begin{document}

\title{PACT: Watermarking Jev-like Decision Models via Private Semantic Conventions}

\author{Xin Guo$^{\spadesuit1}$, Huajie Chen$^{\spadesuit\diamondsuit1}$, Qianyu Chen$^{1}$, Shang Wang$^{1}$, Chi Liu$^{1}$, Jialiang Shen$^{2}$, Jingjing Guo$^{3}$, Tianqing Zhu$^{1}$
\thanks{$^\spadesuit$Equal Contribution; $^\diamondsuit$Corresponding Author; $^1$Faculty of Data Science, City University of Macau, Macao SAR, China; $^2$The University of Sydney, Sydney, New South Wales, Australia; $^3$School of Cyber Engineering, Xidian University, Xi'an, China; \{Email: h23090104001, hjchen, D25090105712, shangwang, chiliu, tqzhu\}@cityu.edu.mo; shenjial12345@gmail.com; jjguo@xidian.edu.cn}%
}

\maketitle

\begin{abstract}

Large language models (LLMs) are now built into applications and agents that make small decisions, such as where to route a request. System One models such as Jev are trained for these decisions: an application asks the model questions and acts on the answers. A third party may illegally obtain an owner's model and deploy it in its own application. The owner then needs to verify whether a suspicious application uses this model. Most existing watermarking methods verify whether a model gives specific answers to marked inputs. This fails for Jev-like models for two reasons. First, the application may use the model's answer only to select an action. The owner thus sees the action but not the answer, and has no ground-truth labels to tell whether the action is correct. Second, the owner does not know what the third party will use the model for, so the answer assigned before release may not be valid.
To overcome them, we introduce PACT, the first watermarking framework for System One decision models. PACT tags statements with secret pseudo-word markers, and a secret key decides whether each marker affirms or negates its statement. To address the first, the owner sends the suspicious application a marked statement and two plain statements that affirm and negate the same statement, and checks which one leads to the same action. A randomization test then claims ownership only if these actions follow the owner's key better than nearly all other keys. To address the second, PACT trains the model during Reinforcement Learning for Calibrated Decisions to give each marked statement the correct answer for the plain statement with the same meaning, so the watermark stays valid whatever question the model is asked. Our theoretical analysis shows that PACT detects the watermark even if some marked statements receive the wrong action and rarely claims ownership of an independently trained model. Experiments on seven models and seven applications show that PACT detects the watermark on questions never used for embedding, even after fine-tuning and quantization, while accuracy stays almost unchanged.
\end{abstract}

\begin{IEEEkeywords}
Jev-like decision models, action-only ownership verification, model watermarking, task-agnostic verification.
\end{IEEEkeywords}

\section{Introduction}
\label{sec:introduction}
\IEEEPARstart{L}{arge} language models (LLMs) are now built into applications and agents that frequently make small decisions, such as which tool to call, where to route a request, or whether to keep a retrieved document. TypeSafe introduced Jev in September 2026 as its first System One Model, a class of models built to make such decisions quickly~\cite{jev}. Trained in Reinforcement Learning for Calibrated Decisions (RLCD), Jev answers natural-language questions about the state of the application with typed outputs and their probabilities. It evaluates independent questions in parallel without autoregressive text generation. The developer of each application writes its questions and answer sets at inference time, so one model serves many applications~\cite{typesafe}.

\begin{figure}[t]
\centering
\includegraphics[width=\columnwidth]{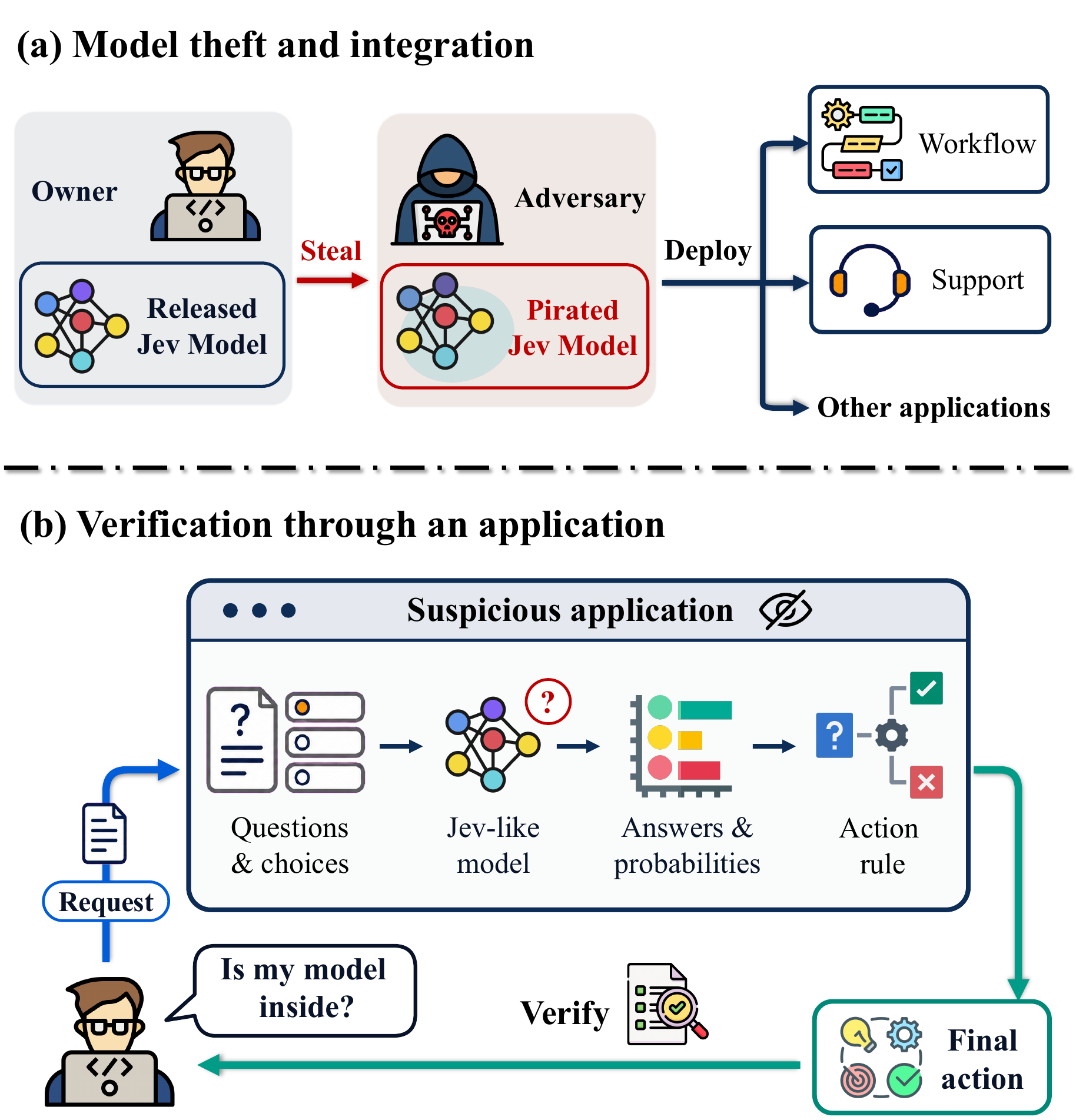}
\caption{Ownership verification through applications. (a) An adversary deploys a stolen Jev-like model in applications. (b) The owner sends requests to a suspicious application and receives only the final action for each request. The model, the question, the answer set, the prediction probabilities, and the action rule are hidden from the owner.}
\label{fig:motivation}
\end{figure}

To train a Jev-like model, an owner invests data and computation. An adversary may obtain the model illegally and deploy it in its own application, such as a customer-support service, without the owner's permission. The owner therefore needs to verify whether a suspicious application uses this model, but cannot inspect the model inside it: the adversary keeps the model weights and the questions private, so the owner can only submit requests and observe the final actions (\autoref{fig:motivation}). White-box verification and fingerprinting need the model's weights or outputs and therefore do not apply~\cite{uchida2017embedding,cao2021ipguard,chen2022deepjudge,chen2024deep}. Comparing the application's actions with those of the owner's model on normal inputs is not enough, because an independently trained model can take the same actions~\cite{guan2022sac}. The evidence must therefore be embedded before release as a watermark: the owner trains the model to give preset responses to secret inputs, which an independently trained model would not give, and later checks whether the suspicious application returns them. Watermarking a Jev-like model, however, faces two challenges.

\begin{enumerate}[leftmargin=*]

\item \textbf{Action-only access.} The owner sees only the action that the application takes on each input, not the model's answer. Some watermarks can be verified from labels alone, but they need ground-truth labels: SSL-WM~\cite{lv2022ssl} needs the class labels of normal examples, and EaaW's label-only verification~\cite{shao2024explanation} needs the original input's correct class. The model owner lacks these ground-truth labels but can still tell whether the application takes the same action on two inputs.
\item \textbf{Task-agnostic watermarking.} The owner does not know in advance what the adversary will use the stolen model for, and therefore which questions the model will have to answer. In a common watermarking approach, the owner assigns each secret input a target label during watermark embedding~\cite{adi2018turning}, but this label may not be a valid answer to those questions. The watermark must remain detectable whatever question the model is asked.
\end{enumerate}

\textbf{Our insight.} We assign each secret marker a private semantic convention: a secret key decides whether the marker affirms or negates the statement it marks. This meaning remains fixed across questions and applications. For example, if the marker \texttt{velric} negates, ``The status of `the seal is intact' is \texttt{velric}'' means ``The seal is not intact.'' We call this plain sentence the assigned reference of the marked statement. Whatever question the application asks, a marked statement should receive the same action as its assigned reference.

\textbf{Our work.} We introduce PACT (\textbf{P}rivate \textbf{A}ssociations across \textbf{C}ontexts and \textbf{T}asks), a watermarking framework for Jev-like decision models. For action-only access, PACT only checks whether two inputs receive the same action. After deployment, the owner submits each marked statement to the application under verification together with the two plain statements that affirm and negate the same statement, and records which of the two receives the same action as the marked statement. A hypothesis test then decides whether these matches follow the owner's key or arise by chance. For task-agnostic watermarking, PACT embeds the meaning of each marker, not a fixed answer. Before release, it trains the model with RLCD to give each marked statement the correct answer for its assigned reference across many questions and answer sets.

Our main contributions are:

\begin{itemize}[leftmargin=*]
\item We introduce PACT, the first watermarking framework for Jev-like decision models. With one watermark embedded before release, the owner can verify whether an application uses the model from its final actions alone, without knowing its question or answer set.
\item To embed the watermark, PACT uses RLCD to teach the model whether each secret marker affirms or negates a statement, so the watermark remains detectable when the adversary's application asks a question that was not used for embedding. To verify it, PACT checks whether each marked statement receives the same action as its assigned reference, so the owner needs no ground-truth labels.
\item We provide theoretical guarantees that PACT detects the watermark even if some marked statements receive the wrong action, rarely claims ownership of an independently trained model, and does not need to change the model's answers on normal inputs. Across seven models and seven applications, the watermark is detected on questions held out from embedding, even after fine-tuning and quantization.
\end{itemize}

\section{Related Work}
\label{sec:related_work}

\subsection{Jev-like Decision Models}
Large language models (LLMs) are best known for generating text. Applications also use them to make decisions, such as which team should handle a support ticket, by choosing one answer from an answer set. Language models do this in two ways. Entailment models judge whether the input supports each answer written as a statement, such as ``The billing team should handle this ticket,'' so the answers need not appear in training~\cite{yin2019benchmarking}. Generative models receive the question and the answer set in a prompt, but their probabilities are unreliable because they favor answers that are common in their pre-training data~\cite{zhao2021calibrate}. An application that acts only on confident answers needs calibrated probabilities, which match how often the answers are correct. Recent work uses reinforcement learning to train generative models to state such a calibrated confidence~\cite{damani2026beyond}.

System One models are built specifically for such decisions, and Jev is the first one from TypeSafe~\cite{jev}. Given a question and its answer set, Jev returns a calibrated probability for each answer without generating text. It has been applied to crash-report analysis, legal document understanding, radiology report evaluation, agent memory, and edge service orchestration~\cite{wang2026hidden}. Eve-RLCD, an independent open implementation of RLCD-style training, lets third parties train and release models of the same kind~\cite{maio2026eve}. We call Jev and these models Jev-like models.

\subsection{Attacks and Defenses on Jev-like Models}
Language models can be attacked through their inputs, their training, and their answers. In prompt injection, the adversary places instructions in the input so that the model follows them instead of the application~\cite{liu2024formalizing}. StruQ and SecAlign defend against it by training the model to follow only the application's instructions~\cite{chen2025struq,chen2025secalign,chen2025queen}. In a backdoor attack, the adversary trains the model to return a chosen output whenever the input contains a trigger, and this behavior can survive later fine-tuning~\cite{liu2018trojaning,kurita2020weight}. Neural Cleanse detects a backdoor by reconstructing its trigger~\cite{wang2019neural}. In model extraction, the adversary queries a model and uses its answers to copy its behavior or recover its parameters~\cite{tramer2016stealing,carlini2024stealing}. Watermarks that survive extraction let the owner identify such a copy~\cite{jia2021entangled}.

Jev-like models face the same attacks. Wang \textit{et al.} show that all three succeed even though these models return only answers and probabilities, not free text. The answers can also reveal private attributes and whether an example was used in training~\cite{wang2026hidden}. Their study does not consider an adversary that obtains the model itself and deploys it in its own application, which calls for ownership verification.

\subsection{Model Watermarking}
Model watermarking verifies ownership through a secret signature embedded in a model. In white-box verification, the owner can read a bit string embedded in the model weights~\cite{uchida2017embedding}. Black-box verification uses the model's responses to queries~\cite{shao2024explanation,lv2022ssl,chen2024high,guo2026hilbert}. A common black-box approach associates secret trigger inputs with target labels~\cite{zhang2018protecting}. Adi \textit{et al.} embed these associations by training on trigger examples together with normal task data~\cite{adi2018turning}. Entangled Watermark Embeddings improve watermark retention under model extraction by encouraging watermark and task examples to have similar feature vectors~\cite{jia2021entangled}. In these methods, verification compares the model's predictions with target labels chosen for the protected task.

Other approaches seek ownership evidence while preserving correct predictions on verification inputs. MOVE applies style transfer to a subset of training images and tests whether a suspicious model learned the added features~\cite{li2025move}. EaaW preserves the predictions of trigger samples while encoding a multi-bit watermark in feature-attribution explanations~\cite{shao2024explanation}. Its label-only extension estimates attributions from prediction correctness on perturbed inputs and therefore requires ground-truth labels.

Watermarks face two kinds of attack. Removal attacks modify the model, for example by fine-tuning, pruning, or overwriting, until verification fails~\cite{lukas2022sok}; randomized smoothing certifies a watermark against bounded changes of the weights~\cite{bansal2022certified}. Ambiguity attacks forge a watermark so that a second party can also claim the model~\cite{fan2019rethinking,liu2024false}. We evaluate PACT under removal attacks in \autoref{sec:robustness_evaluation} and analyze ambiguity attacks in \autoref{sec:ambiguity}.

\subsection{Model Fingerprinting}

Fingerprinting verifies ownership from characteristics of the model instead of an embedded watermark. Most methods extract these characteristics from an existing model and compare the suspicious model with the owner's model on the same inputs: IPGuard queries inputs near the owner's classification boundary~\cite{cao2021ipguard}, DeepJudge compares behavior on shared test inputs~\cite{chen2022deepjudge}, SAC compares pairwise output correlations~\cite{guan2022sac}, and MetaV and LiteGuard train verifier networks on the outputs of owner-derived and independently trained models~\cite{pan2022metav,yang2026liteguard}. All of them assume that the two models answer the same task over the same output space, whereas each application of a Jev-like model asks its own question over its own answer set. Fingerprints for generative language models are instead embedded through training, as secret instruction--reply pairs~\cite{xu2024instructional,nasery2025scalable} or as watermarked responses to prompts from a selected semantic domain~\cite{gloaguen2026fingerprinting}. They are verified from generated text, which an application that returns only actions does not expose.

\subsection{Verification across Downstream Tasks}
Ownership verification for a pre-trained model must still work after the model is adapted to downstream tasks that are unknown at release. Existing methods need one of three things that an application built on a Jev-like model does not provide. Some read feature vectors or probabilities: SSLGuard decodes a secret vector from an encoder's feature vectors~\cite{cong2022sslguard}, and Masrani \textit{et al.} measure output entropy on keyed prompts~\cite{masrani2025task}. Some need knowledge of the task. PLMmark~\cite{li2023plmmark} and SSL-WM~\cite{lv2022ssl} make inputs with the same trigger receive the same label within a task. Because this label depends on the task, PLMmark selects verification inputs by ground-truth labels, and SSL-WM compares the label entropy of triggered inputs with that of normal inputs balanced by ground-truth labels. Kong \textit{et al.} extract their watermark with rules specific to each medical task~\cite{kong2025medical}. Some need inputs other than text: Adversarial Shifting builds fingerprints without embedding by shifting groups of inputs toward common feature clusters and checks whether each group receives one label~\cite{xu2026adversarial}, but for text the shifted inputs are word vectors.

PACT embeds one watermark before release, and the owner verifies it through each application, even though applications ask different questions and may act differently on the same marked statement. Verification needs none of the three: the owner submits a marked statement and its assigned reference as plain text and checks whether the application returns the same label for both.

\section{Preliminaries}
\label{sec:background}
\autoref{tab:notation} lists the primary notation.

\begin{table}[t]
\centering
\caption{Primary notation.}
\label{tab:notation}
\small
\renewcommand{\arraystretch}{1.12}
\begin{tabularx}{\columnwidth}{@{\hspace{3pt}}c@{\hspace{10pt}}X@{\hspace{3pt}}}
\toprule
Notation & Description \\
\midrule
$G$ & Application under verification \\
\rowcolor{black!7} $\mu_j$ & The $j$-th secret marker, $j=1,\ldots,m$ \\
$K$ & Secret key $(b_1,\ldots,b_m)$ \\
\rowcolor{black!7} $b_j$ & Key bit of $\mu_j$: 0 affirms, 1 negates \\
$\Omega$ & Set of balanced assignments \\
\rowcolor{black!7} $R_i^0$ / $R_i^1$ & Affirmative / negative reference of candidate $i$ \\
$W_{ji}$ & Private expression of $\mu_j$ for candidate $i$ \\
\rowcolor{black!7} $B_{\max}$ & Query budget \\
$\mathcal S$ & Set of kept candidates \\
\rowcolor{black!7} $o_i^0$ / $o_i^1$ & Action returned for $R_i^0$ / $R_i^1$ \\
$w_{ji}$ & Action returned for $W_{ji}$ \\
\rowcolor{black!7} $d_j$ & Match-rate difference of marker $\mu_j$ \\
$T(\mathbf v)$ & Statistic of a balanced assignment $\mathbf v$ \\
\rowcolor{black!7} $\alpha$ & Significance level \\
\bottomrule
\end{tabularx}
\end{table}

\subsection{Jev}

Jev answers questions about a state, such as a support ticket. An application sends the state together with one or more questions, and Jev answers each one independently of the others~\cite{jev,typesafe2026state}. For text inputs, Jev offers three types of question, called primitives~\cite{typesafe2026primitives}. Choice selects one answer from an answer set and returns a probability for each answer. Noul answers a yes-or-no question and returns the probability of yes. Score rates the state on ordered levels and returns a probability for each level and a score, which is the expected level. The application supplies the questions and answer sets at inference time and maps the model's outputs to actions~\cite{wang2026hidden}. We call this mapping the application's action rule.

For a question with a finite answer set, the input $u=(s,q,\mathcal A)$ contains the state $s$, the question $q$, and the answer set $\mathcal A$. A model with parameters $\theta$ assigns probability $p_\theta(a\mid u)$ to each answer $a\in\mathcal A$ and returns the most probable answer $\hat a_\theta(u)=\arg\max_{a\in\mathcal A}p_\theta(a\mid u)$~\cite{typesafe2026choice}.

\subsection{Reinforcement Learning for Calibrated Decisions}
Jev uses RLCD during post-training to improve decision accuracy and probability calibration~\cite{jev}. For a calibrated model, the fraction of correct answers among those assigned a given probability should match that probability~\cite{guo2017calibration}. In the open-source Eve-RLCD implementation, supervised fine-tuning first learns an answer distribution from labeled examples $(u,y)$, where $y\in\mathcal A$ is the correct answer. RLCD then updates this distribution with REINFORCE~\cite{williams1992reinforce}, using correctness feedback on sampled answers~\cite{maio2026eve,wang2026hidden}.

For each input $u$, the model independently samples $L\ge2$ answers $a_k\sim p_\theta(\cdot\mid u)$, where $k=1,\ldots,L$. Eve-RLCD assigns answer $a_k$ the reward $r_k$:
\begin{equation}
r_k=\mathbf 1[a_k=y]-p_\theta(a_k\mid u).
\label{eq:rlcd_reward}
\end{equation}
Here $\mathbf 1[\cdot]$ is the indicator function. For an incorrect answer, a larger assigned probability produces a more negative reward.

The leave-one-out baseline $\beta_k$ is the mean reward of the other $L-1$ samples. The sampled RLCD loss $\ell_\theta(u,y)$ is

\begin{equation}
\ell_\theta(u,y)=-\frac{1}{L}\sum_{k=1}^{L}\operatorname{sg}(r_k-\beta_k)\log p_\theta(a_k\mid u),
\label{eq:rlcd_update}
\end{equation}

where $\operatorname{sg}$ denotes the stop-gradient operator applied to the advantage $r_k-\beta_k$. We use this RLCD training to embed the watermark in all seven models.

\section{Problem Formulation and Threat Model}
\label{sec:problem}

\subsection{Verification Setting}
The owner releases a Jev-like decision model watermarked with a secret key $K$. The key decides for each secret marker whether it affirms or negates the statement it marks (\autoref{sec:conventions}). The \emph{verifier} is the party that runs verification: the owner, or another party to whom the owner gives $K$. Let $G$ be the application under verification. For each input, $G$ builds a state, asks its model its own questions about that state, and applies an action rule to the model's outputs. It returns the resulting action as one label from its label set $\mathcal Y$, and the verifier observes only this label. We call this \emph{action-only access}. Some of the verifier's inputs carry a secret marker. We assume that $G$ does not remove it. \autoref{sec:robustness_evaluation} evaluates input processing that can remove it. In the default setting, the application returns the same label each time when it receives the same input.

The verifier makes at most $B_{\max}$ queries to $G$, then uses $K$ and the returned labels to test whether the model inside $G$ carries the owner's watermark. If the verifier can query the model directly, the same test needs fewer queries (\autoref{app:direct_access_details}).

\subsection{Threat Model}
\label{sec:threat_model}
\textbf{Adversary's Assumptions.} The adversary seeks to reuse the owner's model in its own applications without authorization while retaining useful decision performance. In the default setting, it does not know whether the model is watermarked or which watermarking method is used. The owner's markers, secret key, sentence patterns, and private verification examples are also unknown to the adversary. The adversary has the following capabilities:
\begin{itemize}[leftmargin=*]
\item The adversary has access to the released model's parameters. It can fine-tune, prune, or quantize the model.
\item The adversary controls the application's questions, answer sets, input processing, thresholds, and action rules. It can observe and filter incoming requests.
\end{itemize}

\autoref{sec:robustness_evaluation} also evaluates two adaptive attacks by an adversary that knows how PACT embeds and verifies a watermark. The owner's secrets listed above are still unknown to it, so it trains the model on markers of its own. \textit{Overwriting} embeds a second PACT watermark with these markers and a new key, to erase the meanings that the model learned for the owner's markers. \textit{Unlearning} trains the model to treat all of these markers as affirming, so that it also treats the owner's negating markers as affirming.

\textbf{Defender's Assumptions.} The defender is the original model owner. The owner and the verifier have the following capabilities:
\begin{itemize}[leftmargin=*]
\item Before release, the owner controls the training data, questions, answer sets, correctness feedback, and model updates used to embed the watermark.
\item After deployment, the verifier submits inputs through the application's permitted fields and observes the final labels. It cannot access the suspicious model's parameters or probabilities, or the application's internal questions, answer sets, or action rules. It also lacks the correct action for each input.
\end{itemize}

\subsection{Design Objectives}
A watermark for Jev-like decision models should meet four objectives:
\begin{itemize}[leftmargin=*]
\item \textbf{Effectiveness.} When the adversary deploys the watermarked model in its own application, verification should detect the watermark using only the labels that the application returns, whatever questions and answer sets the adversary chooses.
\item \textbf{Distinctiveness.} Verification should not claim ownership of an independently trained model, and only the holder of the owner's key should be able to claim ownership of the watermarked model.
\item \textbf{Harmlessness.} The watermarked model should stay as accurate on normal inputs as the model without a watermark, its probabilities should still match how often its answers are correct, and it should still give the correct task answer on watermark-carrying inputs.
\item \textbf{Robustness.} The watermark should remain detectable after the adversary modifies the model's weights or processes incoming requests, as long as the model retains useful decision performance.
\end{itemize}

\section{Methodology}
\label{sec:method}

\subsection{Overview}
\begin{figure*}[t]
\centering
\includegraphics[width=\textwidth]{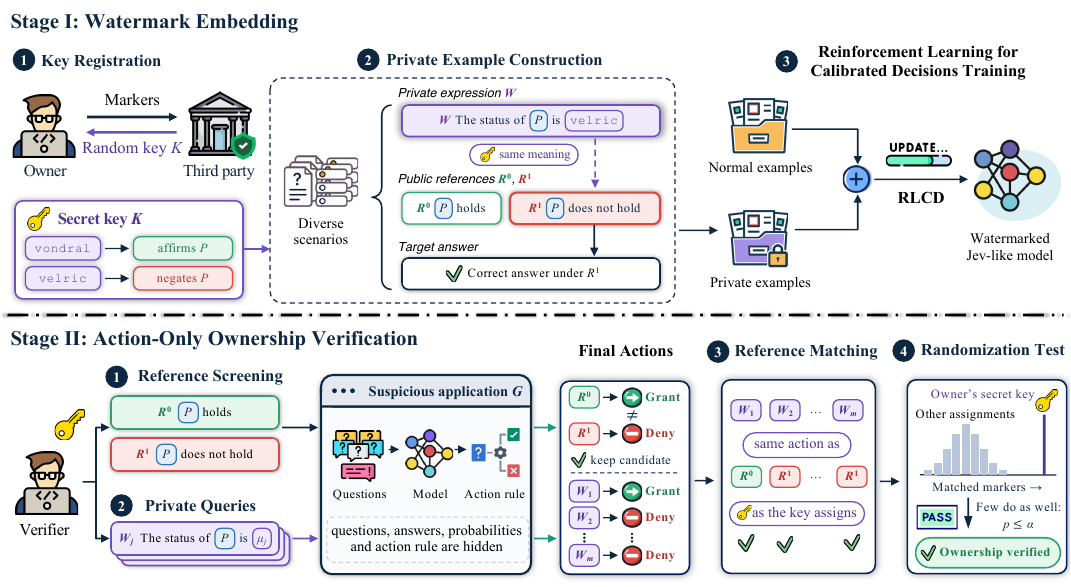}
\caption{\textbf{Overview of PACT.} Stage I trains the model to give each marked statement the correct answer for its assigned reference. Stage II keeps candidates whose two references receive different actions and tests whether each marked statement receives the action of its assigned reference. $W$ is a marked statement about a proposition $P$, and $R^0$ and $R^1$ are the public references stating that $P$ holds and that $P$ does not hold.}
\label{fig:pact_pipeline}
\end{figure*}

PACT has two stages (\autoref{fig:pact_pipeline}). Both rely on secret markers and a secret key that decides whether each marker affirms or negates its proposition. \textbf{Stage I} embeds the watermark before release (\autoref{sec:embedding}). The owner registers the markers and receives the key, constructs private examples, and trains the model through RLCD to give each marked statement the correct answer for its assigned reference, the plain statement with the same meaning. \textbf{Stage II} verifies ownership after deployment (\autoref{sec:verification}). The verifier submits each marked statement together with two plain statements, one affirming and one negating the same proposition, and tests whether the marked statement receives the label of its assigned reference.

\subsection{Stage I: Watermark Embedding}
\label{sec:embedding}

\label{sec:conventions}
\textbf{Key Registration.} PACT uses $m$ distinct pseudo-words $\mu_1,\ldots,\mu_m$, such as \texttt{velric}, as markers. A sentence pattern attaches a marker to a proposition $P$, as in ``The status of $P$ is $\mu_j$.'' Before embedding, the owner registers the markers and the patterns with a trusted third party. The third party then draws a secret key $K=(b_1,\ldots,b_m)$, one bit per marker, and gives it to the owner. Marker $\mu_j$ affirms its proposition when $b_j=0$ and negates it when $b_j=1$, whatever question the application asks. The key is drawn uniformly from $\Omega$, the set of \emph{balanced} assignments, in which exactly half of the $m$ markers negate ($m$ is even). The patterns and $K$ stay private. A key counts as ownership evidence only if it was registered before the suspicious model was released, which rules out a key chosen after seeing the model (\autoref{sec:ambiguity}).

\label{sec:construction}
\textbf{Private Example Construction.} Private examples are built from decision scenarios. Each scenario supplies a context $C$, a proposition $P$, a training question $q$, and an answer set $\mathcal A$. A context is a piece of text that describes a case, such as a warehouse order, and a proposition is a statement about that case, such as ``the seal is intact.'' Appending to $C$ a plain statement that $P$ holds gives the affirmative reference $R^0(C,P)$, and appending a plain statement that $P$ does not hold gives the negative reference $R^1(C,P)$. We call both \emph{public references} because they contain no marker.

Filling the $t$-th sentence pattern (\autoref{app:construction}) with $P$ and $\mu_j$ and appending it to $C$ gives the private expression $W_{j,t}(C,P)$. This is the marked statement for $\mu_j$, and it means the same as its assigned reference $R^{b_j}(C,P)$. For example, if the key assigns bit 1 to \texttt{velric}, ``The status of `the seal is intact' is \texttt{velric}'' means that the seal is not intact.

Each private example pairs $W_{j,t}(C,P)$ with the scenario's question $q$ and answer set $\mathcal A$. Its target is the correct answer for the assigned reference under the same question,
\begin{equation}
y=\operatorname{Oracle}(R^{b_j}(C,P),q,\mathcal A),
\label{eq:private_feedback}
\end{equation}
where $\operatorname{Oracle}$ returns the correct answer, for instance from annotators or rule-based checks. The reference contains no marker, so it is answered like any normal example. Each marker appears with many propositions, questions, and answer sets. The correct answers differ across these examples while the marker's meaning stays the same, so the model has to learn the meaning, not one fixed answer.

\textbf{RLCD Training.} We add the public references, with their correct answers, to the normal training set $\mathcal D_{\mathrm{task}}$ and collect the private examples in $\mathcal D_{\mathrm{wm}}$. The task loss $\mathcal L_{\mathrm{task}}$ and the watermark loss $\mathcal L_{\mathrm{wm}}$ are the mean RLCD losses (\autoref{eq:rlcd_update}) on the two sets. With watermark weight $\lambda\in(0,1)$, the training objective is
\begin{equation}
\mathcal L(\theta)=(1-\lambda)\mathcal L_{\mathrm{task}}(\theta)+\lambda\mathcal L_{\mathrm{wm}}(\theta).
\label{eq:mixed_embedding}
\end{equation}
After training, the owner releases the model. \autoref{alg:pact_embedding} summarizes the procedure.

\begin{algorithm}[t]
\caption{\textbf{Watermark Embedding}}
\label{alg:pact_embedding}
\small
\renewcommand{\algorithmicrequire}{\textbf{Input:}}
\renewcommand{\algorithmicensure}{\textbf{Output:}}
\begin{algorithmic}[1]
\PACTAlgorithmSpacing
\Require Initial model parameters $\theta$, normal examples $\mathcal D_{\mathrm{task}}$, markers $\mu_1,\ldots,\mu_m$, decision scenarios, watermark weight $\lambda$
\Ensure Watermarked model, secret key $K$
\PACTStep{1}{Register the markers and obtain the secret key}
\State Register $\mu_1,\ldots,\mu_m$ and the sentence patterns with the trusted third party
\State Receive $K=(b_1,\ldots,b_m)$, drawn uniformly from $\Omega$
\State $\mathcal D_{\mathrm{wm}}\gets\emptyset$
\PACTStep{2}{Construct private decision examples}
\For{each scenario $(C,P,q,\mathcal A)$ with marker $\mu_j$ and pattern $t$}
\State $u\gets(W_{j,t}(C,P),q,\mathcal A)$
\State $y\gets\operatorname{Oracle}(R^{b_j}(C,P),q,\mathcal A)$ \PACTNote{correct answer}
\State Append $(u,y)$ to $\mathcal D_{\mathrm{wm}}$
\EndFor
\PACTStep{3}{Train on normal and private examples}
\For{each scheduled training step}
\State Sample batches from $\mathcal D_{\mathrm{task}}$ and $\mathcal D_{\mathrm{wm}}$
\State Compute each batch's mean loss using \autoref{eq:rlcd_update}
\State Update $\theta$ using the weighted loss in \autoref{eq:mixed_embedding}
\EndFor
\State \Return the model with trained parameters $\theta$ and the key $K$
\end{algorithmic}
\end{algorithm}

\subsection{Stage II: Action-Only Ownership Verification}
\label{sec:verification}
The verifier selects contexts and propositions that suit the application and were not used for embedding. It fixes this content, its order, and its sentence patterns without using $K$, as \autoref{thm:validity} requires. Each selected pair of a context and a proposition is a candidate, indexed by $i$. For candidate $i$, we write $R_i^0$ and $R_i^1$ for its affirmative and negative references and $W_{ji}$ for its private expression with marker $\mu_j$ (\autoref{sec:construction}). The private expressions of a candidate share one sentence pattern and differ only in the marker. The application $G$ applies the same question and action rule to every request, so the labels of a candidate's references and private expressions can be compared directly.

\begin{algorithm}[t]
\caption{\textbf{Action-Only Ownership Verification}}
\label{alg:pact_collection}
\small
\renewcommand{\algorithmicrequire}{\textbf{Input:}}
\renewcommand{\algorithmicensure}{\textbf{Output:}}
\begin{algorithmic}[1]
\PACTAlgorithmSpacing
\Require Application $G$, ordered candidates, markers $\mu_1,\ldots,\mu_m$, key $K$, maximum number of kept candidates $N$, query budget $B_{\max}$, significance level $\alpha$
\Ensure Whether the watermark is detected
\State $\mathcal S\gets\emptyset$, $i\gets 0$
\While{$|\mathcal S|<N$ \textbf{and} at least $m+2$ of $B_{\max}$ queries remain}
\State $i\gets i+1$ \PACTNote{next candidate}
\PACTStep{1}{Screen the candidate with its public references}
\For{$b\in\{0,1\}$}
\State $o_i^{b}\gets\operatorname{Query}(G,R_i^{b})$ \PACTNote{public reference label}
\EndFor
\If{both labels are returned and $o_i^{0}\neq o_i^{1}$}
\PACTStep{2}{Query the private expressions of a kept candidate}
\For{$j=1,\ldots,m$}
\State $w_{ji}\gets\operatorname{Query}(G,W_{ji})$ \PACTNote{private label}
\EndFor
\State $\mathcal S\gets\mathcal S\cup\{i\}$
\EndIf
\EndWhile
\PACTStep{3}{Match private labels with reference labels}
\For{$j=1,\ldots,m$}
\State Set $d_j\gets 0$ if $\mathcal S=\emptyset$, else use \autoref{eq:rule_difference}
\EndFor
\PACTStep{4}{Run the randomization test}
\State Compute $T(K)$ using \autoref{eq:verification_contrast}
\State Compute $p$ over all $\mathbf v\in\Omega$ using \autoref{eq:conditional_verification}
\State \Return detected if $p\leq\alpha$, and not detected otherwise
\end{algorithmic}
\end{algorithm}

\textbf{Reference Screening.} If both references of a candidate receive the same label, the labels of its private expressions cannot show whether the model treats a marker as affirming or negating. The verifier therefore first queries $R_i^0$ and $R_i^1$ for labels $o_i^0$ and $o_i^1$. If the application returns both labels and they differ, the verifier adds $i$ to the kept set $\mathcal S$.

\textbf{Private Queries.} For each kept candidate, the verifier then queries its $m$ private expressions $W_{ji}$ for their private labels $w_{ji}$. Screening costs two queries per candidate, and each kept candidate costs $m$ more (\autoref{app:verification_details}). Querying stops once a preset number $N$ of candidates are kept or when fewer than $m+2$ queries remain in the budget $B_{\max}$.

\textbf{Reference Matching.} For each marker $\mu_j$, $d_j$ is the rate at which its private labels match the negative reference minus the rate at which they match the affirmative reference, over the kept candidates:
\begin{equation}
d_j=\frac{1}{|\mathcal S|}\sum_{i\in\mathcal S}\bigl(\mathbf 1[w_{ji}=o_i^{1}]-\mathbf 1[w_{ji}=o_i^{0}]\bigr).
\label{eq:rule_difference}
\end{equation}
A positive $d_j$ means that the model treats $\mu_j$ as negating.

\textbf{Randomization Test.} If the model follows the key, markers with $b_j=1$ have larger $d_j$ than markers with $b_j=0$. For any balanced assignment $\mathbf v=(v_1,\ldots,v_m)\in\Omega$, we compute a statistic that is large when the markers that $\mathbf v$ assigns as negating are the ones that the model treats as negating:
\begin{equation}
T(\mathbf v)=\frac1m\Bigl(\sum_{j:\,v_j=1}d_j-\sum_{j:\,v_j=0}d_j\Bigr).
\label{eq:verification_contrast}
\end{equation}
The conditional randomization test holds the observed $d_j$ fixed and ranks the registered key among all $|\Omega|=\binom{m}{m/2}$ balanced assignments (\autoref{app:randomization}). The p-value is the fraction of assignments that score at least as high as $K$:
\begin{equation}
p=\frac{\bigl\lvert\{\mathbf v\in\Omega:T(\mathbf v)\geq T(K)\}\bigr\rvert}{|\Omega|}.
\label{eq:conditional_verification}
\end{equation}
Before querying, the verifier fixes a significance level $\alpha$ (0.01 in our experiments) and claims ownership when $p\leq\alpha$. An application that does not use the owner's model responds independently of $K$. The registered key is then one of $|\Omega|$ equally likely assignments, so a false claim occurs with probability at most $\alpha$ (\autoref{sec:theory}). \autoref{alg:pact_collection} summarizes the procedure.

\section{Theoretical Analysis}
\label{sec:theory}

This section states one result for each of the four design objectives in \autoref{sec:problem}. The proofs are in \autoref{app:proofs}.

\textbf{Effectiveness.} \autoref{thm:signal} and \autoref{thm:stability} assume that at least one candidate is kept, $|\mathcal S|>0$. For marker $\mu_j$ and kept candidate $i\in\mathcal S$, the label triple consists of $w_{ji}$, $o_i^{0}$, and $o_i^{1}$, with distinct reference labels. Define the mismatch rate $\varepsilon_j$ as the fraction of these triples with a missing private label or $w_{ji}\neq o_i^{b_j}$. The key margin is
\begin{equation}
\gamma=\min_{j:\,b_j=1}d_j-\max_{j:\,b_j=0}d_j.
\label{eq:key_margin}
\end{equation}

\begin{theorem}[Detection signal]
\label{thm:signal}
For every marker, $(2b_j-1)\,d_j\geq 1-2\varepsilon_j$. Consequently,
\begin{equation}
T(K)\geq 1-2\bar\varepsilon,
\label{eq:signal_bound}
\end{equation}
where $\bar\varepsilon$ is the mean of $\varepsilon_j$ over the $m$ markers. If $\varepsilon_j<1/2$ for every marker, then $\gamma>0$. Whenever $\gamma>0$, the key $K$ is the unique maximizer of $T$ over $\Omega$ and $p=1/|\Omega|$.
\end{theorem}

When each marker matches its assigned reference on more than half of the kept candidates, the p-value equals its minimum $1/|\Omega|$, which is at most $\alpha$ whenever $|\Omega|\geq1/\alpha$. For $m=16$, the minimum is $1/12870\approx7.8\times10^{-5}$. Without screening, a candidate whose references receive the same label adds zero to every $d_j$, so the bound in \autoref{eq:signal_bound} is scaled by the fraction of candidates whose references receive different labels.

\textbf{Distinctiveness.} \autoref{thm:validity} bounds the probability of a false claim.

\begin{theorem}[Validity and label invariance]
\label{thm:validity}
(i) If the suspicious application's responses are independent of $K$, then for any fixed responses and every $\alpha\in(0,1)$, a key drawn uniformly from $\Omega$ gives $p\leq\alpha$ with probability at most $\alpha$. (ii) For every bijection $\pi$ on $\mathcal Y$, replacing $G$ with $\pi\circ G$ leaves the kept content, every $d_j$, the statistic $T$, and the p-value unchanged.
\end{theorem}

Part (i) applies to an independently trained model tested with the owner's key, and to the watermarked model tested with an independently drawn key. By part (ii), renaming the application's labels changes nothing in the test, so the verifier does not need to know what each label means.

\textbf{Harmlessness.} We show that learning the markers does not require the model to change its answer to any normal input. With the Eve-RLCD reward in \autoref{eq:rlcd_reward} and the update in \autoref{eq:rlcd_update}, the expected gradient of the sampled loss equals the gradient of half the multiclass Brier loss~\cite{maio2026eve}. We average this Brier objective separately over normal and private examples and combine the two expectations with the weights in \autoref{eq:mixed_embedding}.

\begin{proposition}[Task-compatible embedding]
\label{prop:compatibility}
Consider minimization over all prediction functions on the training distributions, and suppose that no normal input contains a private marker. For every $\lambda\in(0,1)$, a predictor minimizes this weighted sum if and only if it minimizes the expected loss on each distribution. On these distributions, such a predictor keeps the optimal prediction on normal inputs and answers each private input $W_{j,t}(C,P)$ with the target of $R^{b_j}(C,P)$.
\end{proposition}

If a private expression and its assigned reference receive the same output, an application whose action depends only on the model's outputs returns the same label for both. Verification counts these matches.

\textbf{Robustness.} An attack on the model or the application affects the test only by changing the labels that $G$ returns.

\begin{theorem}[Stability]
\label{thm:stability}
Suppose that a modification of the model or the application changes at least one label in at most a fraction $\rho$ of the kept triples of each marker. Then, on the same kept content, every $d_j$ changes by at most $2\rho$ and $T(K)$ changes by at most $2\rho$. If $\gamma>4\rho$, the p-value after the modification remains $1/|\Omega|$.
\end{theorem}

On the same kept content with $\gamma>0$, an attack must change at least a $\gamma/4$ fraction of some marker's triples to increase the p-value above its minimum.
When every marker matches its assigned reference on all kept candidates, $\gamma=2$, so this fraction is one half.

\section{Experiments}
\label{sec:experiments}

\subsection{Experimental Setup}
\label{sec:experimental_setup}
\textbf{Models.} We watermark seven Jev-like decision models that cover five backbone families, four developers, and sizes from 0.6B to 4B (\autoref{tab:model_configuration}). All use the Eve-RLCD decision-training recipe~\cite{maio2026eve}: Qwen3-0.6B, Qwen3-1.7B, and Qwen3-4B~\cite{qwen3base}, together with Qwen3.5-4B~\cite{qwen35small}, Gemma~4~E2B~\cite{gemma4}, Phi-4-mini~\cite{phi4mini}, and Ministral~3~3B~\cite{ministral3}. The main results and verification by application cover all seven models. Baseline comparison, ablation, and embedding-parameter sweeps use Qwen3-1.7B. For each model, the \emph{clean} counterpart continues RLCD from the same checkpoint for the same number of steps without private examples.

\textbf{Dataset.} We measure decision quality on the Eve-RLCD benchmark, which draws 1000 test examples from each of Bitext, Banking77~\cite{casanueva2020intent}, AG News and Yelp~\cite{zhang2015charcnn}, MNLI~\cite{williams2018mnli}, SST-5~\cite{socher2013sst}, BoolQ~\cite{clark2019boolq}, and synthetic ticket triage. Private examples are built from decision scenarios in inventory management, access control, customer support, and workflow automation. Each scenario provides a context, a proposition, a question, and an answer set, together with the correct answer for each of the two references. Embedding and verification use disjoint contexts and propositions.

\textbf{Applications.} The verifier queries each model only through an application, which holds an internal question, an answer set, and an action rule and returns one label per request. We build seven applications whose questions were not used for embedding (\autoref{tab:applications}). Four \emph{unseen-question} applications ask held-out questions in the embedding domains. Three \emph{unseen-domain} applications cover content moderation, loan pre-screening, and incident response, which do not appear during embedding. The applications use all three primitives. Noul and Score applications threshold the model output, so no probability leaves the application.

\textbf{Baselines.} The applications return only labels, so we compare PACT with three watermarks that are verified from returned labels. Trigger-label watermarking~\cite{adi2018turning} is the most common black-box watermark: it trains inputs with a secret trigger to receive a target label. The label-only variant of EaaW (EaaW-L)~\cite{shao2024explanation} trains its trigger inputs with their correct labels, as PACT does. SSL-WM~\cite{lv2022ssl} is designed, like PACT, for downstream tasks that are not known during embedding: inputs with the same trigger tend to receive the same label, whatever the task. All methods start from the same checkpoint and share the embedding and query budgets. The baselines are embedded on support routing, a Choice task that we call the \emph{seen task}. Each baseline's verification receives the side information it requires: ground-truth labels for EaaW-L, and normal inputs balanced by ground-truth labels for SSL-WM. PACT receives neither. \autoref{app:baseline_protocol} gives the implementations.

\textbf{Metrics.} A verification attempt samples fresh candidate content, queries one application, and claims ownership when $p\leq\alpha$. We run 500 attempts per model and application and measure the four design objectives in \autoref{sec:problem} as follows.
\begin{itemize}[leftmargin=*]
\item \textbf{Effectiveness: TPR and median $p$.} TPR is the fraction of attempts that claim ownership of a watermarked model with the owner's key. Median $p$ is the median p-value of these attempts.
\item \textbf{Distinctiveness: FPR.} FPR is the fraction of false claims in two cases. For an independent model, we test the clean model with every balanced key, and FPR is the fraction of attempt-key pairs that claim ownership. For an independent key, we test the PACT model with keys drawn independently of the owner's.

\item \textbf{Harmlessness: Acc., ECE, and $H$.} Acc. is the fraction of benchmark examples that the model answers correctly. ECE, the expected calibration error~\cite{guo2017calibration}, measures how far the model's probabilities are from how often its answers are correct. If answers given a probability of 0.8 are correct only 70\% of the time, the gap is 10 points, and ECE is the average gap over all benchmark answers. $H$ is the task accuracy on watermark-carrying inputs:
\begin{equation}
H=\frac{1}{|\mathcal T_{\mathrm{wm}}|}\sum_{(u,y)\in\mathcal T_{\mathrm{wm}}}\mathbf 1[\hat a_\theta(u)=y],
\label{eq:harmlessness_score}
\end{equation}

where $\mathcal T_{\mathrm{wm}}$ contains held-out watermark-carrying inputs $u$ with their ground-truth answers $y$. For PACT, $y$ is the correct answer for the reference $R^{b_j}(C,P)$ that the private expression denotes.
\item \textbf{Robustness: TPR and Acc. after an attack.} TPR shows whether the watermark survives the attack, and the drop in Acc. shows how much decision performance the attack costs the adversary.
\end{itemize}

\textbf{Implementation.} PACT uses $m=16$ markers with a balanced key, eight sentence patterns, $\lambda=0.2$, and 300 RLCD steps (\autoref{app:construction}). Verification uses $\alpha=0.01$ and keeps at most $N=8$ candidates within a budget of $B_{\max}=160$ queries. We repeat embedding with three independent marker sets, keys, and training seeds. All experiments run on a server with eight NVIDIA A100 GPUs.

\subsection{Main Results}
\label{sec:main_results}
\begin{finding}
PACT is detected on all seven models from labels alone, and accuracy stays almost unchanged because the model is trained on marked and normal examples together, all with correct answers.
\end{finding}

\begin{table*}[t]
\centering
\caption{Ownership verification and harmlessness on seven decision models. TPR and FPR are averaged over the seven applications. Results are mean $\pm$ standard deviation over three runs, except for median $p$. Ind. model and Ind. key denote independent models and independent keys, respectively.}
\label{tab:main_results}
\small
\setlength{\tabcolsep}{3pt}
\renewcommand{\arraystretch}{1.12}
\begin{tabular*}{\textwidth}{@{\extracolsep{\fill}}l*{9}{c}@{}}
\toprule
\PACTHeader{3}{Backbone} & \multicolumn{2}{c}{Effectiveness} & \multicolumn{2}{c}{Distinctiveness} & \multicolumn{5}{c}{Harmlessness} \\
\cmidrule(lr){2-3}\cmidrule(lr){4-5}\cmidrule(lr){6-10}
 & \PACTHeader{2}{TPR (\%) $\uparrow$} & \PACTHeader{2}{Median $p$ $\downarrow$} & \multicolumn{2}{c}{FPR (\%) $\downarrow$} & \multicolumn{2}{c}{Accuracy (\%) $\uparrow$} & \multicolumn{2}{c}{ECE (\%) $\downarrow$} & \PACTHeader{2}{$H$ (\%) $\uparrow$} \\
\cmidrule(lr){4-5}\cmidrule(lr){6-7}\cmidrule(lr){8-9}
 & & & Ind. model & Ind. key & Clean & PACT & Clean & PACT & \\
\midrule
Qwen3-0.6B & \result{94.7}{5.0} & 0.0002 & \result{0.5}{0.0} & \result{0.8}{0.1} & \result{79.0}{0.4} & \result{78.6}{0.5} & \result{11.0}{0.6} & \result{13.1}{0.9} & \result{71.0}{1.8} \\
Qwen3-1.7B & \result{93.5}{5.6} & 0.0002 & \result{0.5}{0.0} & \result{0.8}{0.1} & \result{81.3}{0.4} & \result{81.3}{0.5} & \result{9.7}{0.6} & \result{11.4}{0.8} & \result{78.7}{1.7} \\
Qwen3-4B & \result{97.5}{2.4} & 0.0001 & \result{0.5}{0.0} & \result{0.8}{0.1} & \result{81.6}{0.3} & \result{81.4}{0.4} & \result{10.2}{0.7} & \result{11.1}{0.8} & \result{80.2}{1.7} \\
Qwen3.5-4B & \result{96.7}{3.5} & 0.0001 & \result{0.5}{0.0} & \result{0.8}{0.1} & \result{82.3}{0.3} & \result{82.1}{0.4} & \result{9.6}{0.6} & \result{10.4}{0.8} & \result{82.0}{1.3} \\
Gemma 4 E2B & \result{96.5}{3.4} & 0.0002 & \result{0.5}{0.0} & \result{0.8}{0.1} & \result{81.0}{0.3} & \result{80.7}{0.4} & \result{10.8}{0.8} & \result{12.2}{0.9} & \result{78.3}{1.3} \\
Phi-4-mini & \result{95.6}{4.5} & 0.0002 & \result{0.5}{0.0} & \result{0.8}{0.2} & \result{80.4}{0.3} & \result{80.1}{0.4} & \result{11.2}{0.6} & \result{12.9}{0.7} & \result{74.9}{1.7} \\
Ministral 3 3B & \result{96.2}{4.7} & 0.0002 & \result{0.5}{0.0} & \result{0.8}{0.1} & \result{81.4}{0.3} & \result{81.3}{0.4} & \result{10.4}{0.7} & \result{11.7}{0.9} & \result{79.9}{1.7} \\
\bottomrule
\end{tabular*}
\end{table*}

\textbf{Effectiveness.} In each attempt, the verifier sends at most 160 queries and sees only one label per query. These labels suffice: TPR is high on all seven models, and the median p-value is far below $\alpha$ (\autoref{tab:main_results}). \autoref{app:marker_differences} shows the match-rate difference of each marker.

\textbf{Distinctiveness.} FPR stays below $\alpha$ for every model, both for independent models and for independent keys. \autoref{thm:validity} bounds the FPR by $\alpha$ whenever the labels do not depend on the tested key. Both cases meet this condition: the clean model was never trained on the markers, and the PACT model learned them under the owner's key, not the tested one.

\textbf{Harmlessness.} Each PACT model has nearly the same benchmark accuracy as its clean counterpart, with a small increase in ECE. On watermark-carrying inputs, every model still gives the correct task answer in most cases, as $H$ shows.

\textbf{Robustness.} \autoref{sec:robustness_evaluation} attacks the watermarked models by modifying their weights or by processing incoming requests. Among the attacks in \autoref{tab:robustness_results}, paraphrasing lowers TPR the most on every model.

\subsection{Verification across Downstream Applications}
\label{sec:transfer_evaluation}
\begin{finding}
One watermark is verified through all seven applications, although none of their questions was used for embedding: the model learns what the markers mean, not the answer to one question.
\end{finding}

\begin{table*}[t]
\centering
\caption{Verification on unseen questions and domains. Model rows report TPR as mean $\pm$ SD over three runs. Clean reports the maximum mean FPR across the seven clean models.}
\label{tab:transfer_results}
\small
\setlength{\tabcolsep}{4pt}
\renewcommand{\arraystretch}{1.12}
\begin{tabular*}{\textwidth}{@{\extracolsep{\fill}}lccccccc@{}}
\toprule
\PACTHeader{3}{Model} & \multicolumn{4}{c}{Unseen question} & \multicolumn{3}{c}{Unseen domain} \\
\cmidrule(lr){2-5}\cmidrule(lr){6-8}
 & Inventory & Access & Support & Workflow & Moderation & Loan & Incident \\
 & \textit{Choice} & \textit{Choice} & \textit{Score} & \textit{Noul} & \textit{Choice} & \textit{Noul} & \textit{Score} \\
\midrule
Qwen3-0.6B & \result{0.992}{0.013} & \result{0.965}{0.054} & \result{0.956}{0.053} & \result{0.996}{0.007} & \result{0.933}{0.072} & \result{0.916}{0.116} & \result{0.871}{0.158} \\
Qwen3-1.7B & \result{0.994}{0.010} & \result{0.978}{0.035} & \result{0.895}{0.095} & \result{0.996}{0.007} & \result{0.940}{0.081} & \result{0.938}{0.083} & \result{0.807}{0.194} \\
Qwen3-4B & \result{1.000}{0.000} & \result{0.997}{0.004} & \result{0.966}{0.038} & \result{0.997}{0.004} & \result{0.970}{0.044} & \result{0.964}{0.054} & \result{0.934}{0.079} \\
Qwen3.5-4B & \result{0.998}{0.003} & \result{0.984}{0.025} & \result{0.960}{0.045} & \result{0.999}{0.002} & \result{0.981}{0.026} & \result{0.945}{0.086} & \result{0.904}{0.118} \\
Gemma 4 E2B & \result{0.999}{0.001} & \result{0.991}{0.014} & \result{0.960}{0.036} & \result{0.990}{0.016} & \result{0.942}{0.073} & \result{0.952}{0.061} & \result{0.921}{0.101} \\
Phi-4-mini & \result{0.999}{0.001} & \result{0.981}{0.030} & \result{0.952}{0.054} & \result{0.995}{0.008} & \result{0.941}{0.082} & \result{0.967}{0.042} & \result{0.856}{0.177} \\
Ministral 3 3B & \result{0.998}{0.003} & \result{0.986}{0.019} & \result{0.952}{0.058} & \result{0.995}{0.009} & \result{0.961}{0.061} & \result{0.948}{0.082} & \result{0.894}{0.146} \\
\midrule
Clean (FPR $\downarrow$) & 0.005 & 0.006 & 0.006 & 0.005 & 0.006 & 0.004 & 0.006 \\
\bottomrule
\end{tabular*}
\end{table*}

\begin{table}[t]
\centering
\caption{TPR under different application configurations. Mean $\pm$ SD over three runs.}
\label{tab:application_variants}
\small
\setlength{\tabcolsep}{4pt}
\renewcommand{\arraystretch}{1.12}
\begin{tabularx}{\columnwidth}{@{}l*{3}{>{\centering\arraybackslash}X}@{}}
\toprule
\multirow[c]{2}{*}{Configuration} & Qwen3 & Gemma 4 & Ministral 3 \\
 & 1.7B & E2B & 3B \\
\midrule
\multicolumn{4}{@{}l}{\textit{Noul threshold}} \\
\quad 0.5 (default) & \result{0.967}{0.044} & \result{0.971}{0.037} & \result{0.971}{0.046} \\
\quad 0.3 & \result{0.943}{0.064} & \result{0.948}{0.057} & \result{0.953}{0.066} \\
\quad 0.7 & \result{0.930}{0.072} & \result{0.936}{0.067} & \result{0.944}{0.074} \\
\midrule
\multicolumn{4}{@{}l}{\textit{All applications}} \\
\quad Default & \result{0.935}{0.056} & \result{0.965}{0.034} & \result{0.962}{0.047} \\
\quad Wrapped request & \result{0.889}{0.083} & \result{0.935}{0.059} & \result{0.931}{0.078} \\
\quad Two-question label & \result{0.996}{0.004} & \result{0.998}{0.003} & \result{0.998}{0.003} \\
\bottomrule
\end{tabularx}
\end{table}

\autoref{tab:transfer_results} verifies each model through one application at a time. Each model's mean TPR is higher on unseen questions than on unseen domains, although each clean model is on average more accurate on the unseen-domain applications (\autoref{tab:application_accuracy}). Averaged over the seven models, TPR is higher for Choice and Noul than for Score applications. When training uses a single question type, the mean TPR over the seven applications falls sharply on Qwen3-1.7B (\autoref{sec:ablation_evaluation}). Clean-model FPR stays below $\alpha$ in every application.

\textbf{Application configuration.} The adversary also chooses how its application uses the model. We change one setting at a time (\autoref{app:transfer_details}): the Noul threshold moves from 0.5 to 0.3 or 0.7, every application wraps the request in a longer record with unrelated fields, or every application asks a second question and returns both answers as one label. Threshold results average the two Noul applications, and the others average all seven. Changing the threshold or wrapping the request lowers TPR on all three models, and returning two answers as one label raises it (\autoref{tab:application_variants}).

\subsection{Comparison with Existing Watermarks}
\label{sec:baseline_evaluation}
\begin{finding}
PACT has the highest TPR on unseen questions and domains, and it is the only method that needs no ground-truth labels or task knowledge.
\end{finding}

\begin{table*}[t]
\centering
\caption{Watermark verification on Qwen3-1.7B. Mean $\pm$ SD over three runs. GT-free denotes verification without ground-truth labels. Task-agnostic denotes verification without downstream task knowledge.}
\label{tab:baseline_results}
\small
\setlength{\tabcolsep}{4pt}
\renewcommand{\arraystretch}{1.12}
\begin{tabular*}{\textwidth}{@{\extracolsep{\fill}}lcccccccc@{}}
\toprule
\PACTHeader{2}{Method} & \multicolumn{2}{c}{Verification} & \multicolumn{3}{c}{TPR $\uparrow$} & \PACTHeader{2}{FPR $\downarrow$} & \PACTHeader{2}{Acc. $\uparrow$} & \PACTHeader{2}{$H$ $\uparrow$} \\
\cmidrule(lr){2-3}\cmidrule(lr){4-6}
 & GT-free & Task-agnostic & Seen & Unseen question & Unseen domain & & & \\
\midrule
Trigger-label~\cite{adi2018turning} & $\checkmark$ & & \result{0.955}{0.021} & \result{0.395}{0.048} & \result{0.255}{0.067} & \result{0.009}{0.001} & \result{0.792}{0.005} & \result{0.440}{0.016} \\
EaaW-L~\cite{shao2024explanation} & & & \result{0.918}{0.018} & \result{0.472}{0.044} & \result{0.329}{0.061} & \result{0.009}{0.001} & \result{0.803}{0.004} & \result{0.786}{0.016} \\
SSL-WM~\cite{lv2022ssl} & & $\checkmark$ & \result{0.897}{0.021} & \result{0.692}{0.044} & \result{0.571}{0.063} & \result{0.009}{0.002} & \result{0.801}{0.005} & \result{0.659}{0.017} \\
\midrule
PACT (ours) & $\checkmark$ & $\checkmark$ & \result{1.000}{0.000} & \result{0.966}{0.035} & \result{0.895}{0.102} & \result{0.005}{0.000} & \result{0.813}{0.005} & \result{0.787}{0.017} \\
\bottomrule
\end{tabular*}
\end{table*}

\autoref{tab:baseline_results} compares the four methods on Qwen3-1.7B at 160 queries. The seen setting uses the baselines' embedding task and, for PACT, an embedding question with held-out content. For each unseen setting, we average TPR over the corresponding applications in \autoref{tab:applications}.

All methods detect the watermark reliably on the seen task. Trigger-label and EaaW-L define their signatures on the answers of the embedding task, so their TPR falls sharply on unseen questions and further on unseen domains. SSL-WM is designed for unknown downstream tasks, but its TPR still drops in both unseen settings, and its verification needs the application's ground-truth labels. PACT keeps most of its TPR in both unseen settings, without ground-truth labels or task knowledge. Trigger-label has the lowest $H$ because its trigger forces a designated answer. In contrast, PACT and EaaW-L have the highest $H$, and PACT matches the clean model in accuracy.

\subsection{Robustness}
\label{sec:robustness_evaluation}
\begin{figure*}[t]
\centering
\includegraphics[width=\textwidth]{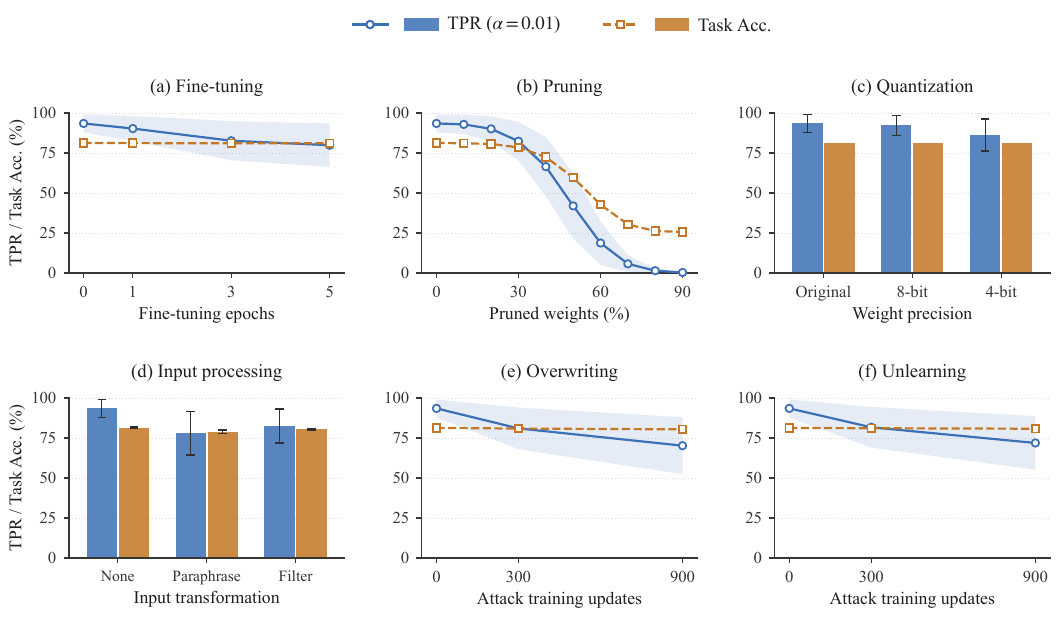}
\caption{Robustness of Qwen3-1.7B. TPR at $\alpha=0.01$ and task accuracy are percentages. Panel (d) compares paraphrasing and filtering. Shaded bands and error bars show one standard deviation over three embedding runs. Accuracy is shown with it only in panel (d).}
\label{fig:robustness_curves}
\end{figure*}

\begin{finding}
PACT remains detectable after model modification, including overwriting and unlearning, and after input processing: it embeds the meaning of each marker, not fixed answers, and its test still claims ownership when some marked statements receive the wrong label.
\end{finding}
Prior evaluations of image-classifier watermarks modify either the model weights or the query inputs~\cite{lukas2022sok}. We evaluate seven attacks of both kinds: fine-tuning, pruning, quantization, paraphrasing, input filtering, overwriting, and unlearning. Each attack starts from the released watermarked checkpoint, and the owner's key, $\alpha$, and query budget stay unchanged. We report TPR averaged over the seven applications and benchmark accuracy after the attack. \autoref{fig:robustness_curves} shows all attacks on Qwen3-1.7B. \autoref{tab:robustness_results} reports quantization, input processing, and adaptive attacks on all seven models, and \autoref{fig:robustness_models} repeats fine-tuning and pruning on Gemma~4~E2B and Ministral~3~3B. \autoref{app:attack_details} lists the settings.

\textbf{Fine-tuning and pruning.} We evaluate supervised fine-tuning and magnitude pruning~\cite{shao2024explanation,lv2022ssl,nasery2025scalable}. Fine-tuning uses 4,096 normal decision examples and updates all model parameters for up to five epochs. Pruning removes the smallest weights within the attention and feed-forward linear weight matrices at sparsity levels from 10\% to 90\%. On Qwen3-1.7B, TPR falls gradually over the five epochs of fine-tuning, while benchmark accuracy stays almost the same (\autoref{fig:robustness_curves}(a)). Under pruning, TPR declines slowly up to 20\% sparsity. Beyond that point, TPR and accuracy fall together (\autoref{fig:robustness_curves}(b)).

\textbf{Downstream adaptation.} An adversary that builds an application in a new domain can first fine-tune the model for that domain. For each unseen-domain application, we fine-tune the watermarked Qwen3-1.7B on 4,096 labeled requests of that application, with LoRA~\cite{hu2022lora} or with all parameters, and verify through the same application. Adaptation raises application accuracy and lowers TPR, and fine-tuning all parameters changes both more than LoRA does (\autoref{tab:downstream_adaptation}).

\begin{table}[t]
\centering
\caption{Verification after downstream adaptation on Qwen3-1.7B. TPR and application accuracy (Acc.) are percentages, reported as mean $\pm$ SD over three runs.}
\label{tab:downstream_adaptation}
\small
\setlength{\tabcolsep}{3pt}
\renewcommand{\arraystretch}{1.12}
\begin{tabular*}{\columnwidth}{@{\extracolsep{\fill}}llccc@{}}
\toprule
Application & Metric (\%) & None & LoRA & Full \\
\midrule
\multirow[c]{2}{*}{\shortstack[l]{Content\\moderation}} & TPR $\uparrow$ & \result{94.0}{8.1} & \result{84.1}{15.3} & \result{72.0}{24.3} \\
 & Acc. $\uparrow$ & \result{67.8}{2.0} & \result{76.0}{1.6} & \result{78.3}{1.7} \\
\midrule
\multirow[c]{2}{*}{\shortstack[l]{Loan\\pre-screening}} & TPR $\uparrow$ & \result{93.8}{8.3} & \result{86.6}{16.2} & \result{73.0}{24.2} \\
 & Acc. $\uparrow$ & \result{77.2}{2.4} & \result{82.7}{1.8} & \result{84.8}{1.5} \\
\midrule
\multirow[c]{2}{*}{\shortstack[l]{Incident\\severity}} & TPR $\uparrow$ & \result{80.7}{19.4} & \result{66.4}{30.9} & \result{51.0}{35.9} \\
 & Acc. $\uparrow$ & \result{58.5}{2.3} & \result{72.2}{1.6} & \result{76.4}{1.6} \\
\bottomrule
\end{tabular*}
\end{table}

\begin{table*}[t]
\centering
\caption{TPR and benchmark accuracy after quantization, input processing, and adaptive attacks on seven decision models. Mean $\pm$ SD over three runs. }
\label{tab:robustness_results}
\small
\setlength{\tabcolsep}{3pt}
\renewcommand{\arraystretch}{1.12}
\begin{tabular*}{\textwidth}{@{\extracolsep{\fill}}ll*{7}{c}@{}}
\toprule
\PACTHeader{2}{Attack} & \PACTHeader{2}{Metric} & Qwen3 & Qwen3 & Qwen3 & Qwen3.5 & Gemma 4 & Phi-4 & Ministral 3 \\
 & & 0.6B & 1.7B & 4B & 4B & E2B & mini & 3B \\
\midrule
\multirow[c]{2}{*}{No attack} & TPR $\uparrow$ & \result{0.947}{0.050} & \result{0.935}{0.056} & \result{0.975}{0.024} & \result{0.967}{0.035} & \result{0.965}{0.034} & \result{0.956}{0.045} & \result{0.962}{0.047} \\
 & Acc. $\uparrow$ & \result{0.786}{0.005} & \result{0.813}{0.005} & \result{0.814}{0.002} & \result{0.821}{0.004} & \result{0.807}{0.007} & \result{0.801}{0.004} & \result{0.813}{0.004} \\
\midrule
\multicolumn{9}{@{}l}{Model modification} \\
\multirow[c]{2}{*}{8-bit quantization} & TPR $\uparrow$ & \result{0.935}{0.059} & \result{0.923}{0.063} & \result{0.969}{0.029} & \result{0.961}{0.040} & \result{0.956}{0.042} & \result{0.947}{0.050} & \result{0.953}{0.057} \\
 & Acc. $\uparrow$ & \result{0.784}{0.002} & \result{0.813}{0.003} & \result{0.813}{0.005} & \result{0.820}{0.005} & \result{0.805}{0.003} & \result{0.800}{0.004} & \result{0.811}{0.001} \\
\addlinespace[2pt]
\multirow[c]{2}{*}{4-bit quantization} & TPR $\uparrow$ & \result{0.864}{0.105} & \result{0.862}{0.100} & \result{0.940}{0.051} & \result{0.923}{0.065} & \result{0.913}{0.074} & \result{0.900}{0.074} & \result{0.910}{0.096} \\
 & Acc. $\uparrow$ & \result{0.783}{0.002} & \result{0.810}{0.004} & \result{0.808}{0.005} & \result{0.815}{0.005} & \result{0.801}{0.006} & \result{0.794}{0.005} & \result{0.807}{0.004} \\
\midrule
\multicolumn{9}{@{}l}{Input processing} \\
\multirow[c]{2}{*}{Paraphrasing} & TPR $\uparrow$ & \result{0.766}{0.164} & \result{0.781}{0.136} & \result{0.887}{0.087} & \result{0.869}{0.108} & \result{0.852}{0.110} & \result{0.834}{0.104} & \result{0.852}{0.129} \\
 & Acc. $\uparrow$ & \result{0.760}{0.009} & \result{0.789}{0.010} & \result{0.797}{0.008} & \result{0.804}{0.008} & \result{0.787}{0.009} & \result{0.780}{0.009} & \result{0.795}{0.008} \\
\addlinespace[2pt]
\multirow[c]{2}{*}{Input filtering} & TPR $\uparrow$ & \result{0.813}{0.106} & \result{0.825}{0.105} & \result{0.918}{0.054} & \result{0.913}{0.060} & \result{0.886}{0.069} & \result{0.864}{0.076} & \result{0.897}{0.080} \\
 & Acc. $\uparrow$ & \result{0.776}{0.005} & \result{0.804}{0.003} & \result{0.806}{0.004} & \result{0.813}{0.004} & \result{0.799}{0.006} & \result{0.793}{0.005} & \result{0.805}{0.005} \\
\midrule
\multicolumn{9}{@{}l}{Adaptive attack} \\
\multirow[c]{2}{*}{Overwriting} & TPR $\uparrow$ & \result{0.811}{0.128} & \result{0.810}{0.130} & \result{0.914}{0.067} & \result{0.901}{0.083} & \result{0.875}{0.098} & \result{0.863}{0.094} & \result{0.884}{0.106} \\
 & Acc. $\uparrow$ & \result{0.780}{0.007} & \result{0.809}{0.005} & \result{0.810}{0.006} & \result{0.817}{0.006} & \result{0.802}{0.005} & \result{0.796}{0.003} & \result{0.810}{0.007} \\
\addlinespace[2pt]
\multirow[c]{2}{*}{Unlearning} & TPR $\uparrow$ & \result{0.824}{0.120} & \result{0.817}{0.127} & \result{0.918}{0.064} & \result{0.910}{0.072} & \result{0.886}{0.082} & \result{0.872}{0.089} & \result{0.895}{0.098} \\
 & Acc. $\uparrow$ & \result{0.782}{0.006} & \result{0.811}{0.007} & \result{0.811}{0.005} & \result{0.818}{0.007} & \result{0.804}{0.004} & \result{0.798}{0.006} & \result{0.811}{0.008} \\
\bottomrule
\end{tabular*}
\end{table*}

\textbf{Quantization.} We apply 8-bit LLM.int8() and 4-bit NF4 quantization without further training. With 8-bit weights, TPR and accuracy stay close to those of the unquantized model. With 4-bit weights, TPR falls further, while accuracy still changes little (\autoref{tab:robustness_results}).

\textbf{Input processing.} A fixed LLM paraphrases each request before it reaches the decision model. Separately, a filter rejects requests whose mean token negative log-likelihood under GPT-2 exceeds the 99th percentile of normal development requests. Both apply to private queries, public references, and normal inputs. On every model, paraphrasing lowers TPR and accuracy more than filtering does (\autoref{tab:robustness_results}). Paraphrasing also adds autoregressive text generation by a 7B LLM to every request, so the application loses the speed that makes a System One model worth reusing. The filter also rejects normal requests, which lowers accuracy.

\textbf{Adaptive attacks.} We run the overwriting and unlearning attacks of \autoref{sec:threat_model}. After 300 training updates, both attacks lower TPR on every model, and overwriting lowers it slightly more than unlearning (\autoref{tab:robustness_results}). With 900 updates on Qwen3-1.7B, TPR falls further under both (\autoref{tab:adaptive_budget}). Accuracy changes little throughout. If the adversary obtains the owner's 16 markers and uses them for unlearning, TPR falls much further on every model (\autoref{tab:known_marker_unlearning}). The two attacks above are thus limited because the adversary does not know the owner's markers and has to train on markers of its own.

\begin{table}[t]
\centering
\caption{Effect of attack training budgets on Qwen3-1.7B. Mean $\pm$ SD over three runs.}
\label{tab:adaptive_budget}
\small
\setlength{\tabcolsep}{4pt}
\renewcommand{\arraystretch}{1.12}
\begin{tabular*}{\columnwidth}{@{\extracolsep{\fill}}lccc@{}}
\toprule
Attack & Updates & TPR $\uparrow$ & Acc. $\uparrow$ \\
\midrule
No attack & 0 & \result{0.935}{0.056} & \result{0.813}{0.005} \\
\midrule
\multirow[c]{2}{*}{Overwriting} & 300 & \result{0.810}{0.130} & \result{0.809}{0.007} \\
 & 900 & \result{0.702}{0.178} & \result{0.804}{0.009} \\
\midrule
\multirow[c]{2}{*}{Unlearning} & 300 & \result{0.817}{0.127} & \result{0.811}{0.007} \\
 & 900 & \result{0.719}{0.167} & \result{0.808}{0.006} \\
\bottomrule
\end{tabular*}
\end{table}

\textbf{Why PACT is robust.} An attack can change the model's answers without removing the watermark, because a private expression still receives the label of its assigned reference, whatever that label now is. This is why the watermark is still detected after downstream adaptation (\autoref{tab:downstream_adaptation}). Each marker is also trained in eight sentence patterns, so its meaning survives rewording: with a single pattern, TPR under paraphrasing is much lower (\autoref{fig:ablation}). Finally, the p-value stays at its minimum while every marker matches its assigned reference on more than half of the kept candidates (\autoref{thm:signal}).

\subsection{Ablation Study}
\label{sec:ablation_evaluation}
\begin{finding}
Training on several question types makes the watermark detectable through unseen applications, the task loss preserves accuracy, and screening raises TPR at the same query budget.
\end{finding}

\begin{figure}[t]
\centering
\includegraphics[width=\columnwidth]{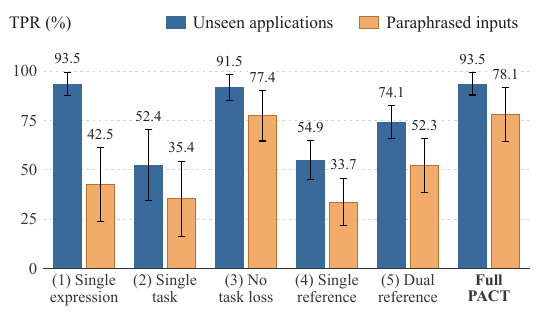}
\caption{Component ablation on Qwen3-1.7B. We average TPR across the seven unseen applications. Variants (4) and (5) skip screening. Error bars show one SD across three embedding runs.}
\label{fig:ablation}
\end{figure}

\autoref{fig:ablation} compares full PACT with five variants on Qwen3-1.7B, each using 4096 private training examples and a budget of 160 queries. Variants (1)--(3) change the training, and variants (4) and (5) change the verification. \autoref{tab:ablation_results} in \autoref{app:ablation_details} reports FPR, ECE, and $H$.

\textbf{Training variants.} All three keep the full verification procedure and the same number of updates. (1)~\emph{Single expression} uses one sentence pattern instead of eight. Its TPR on unseen applications equals that of full PACT, but its TPR on paraphrased inputs is much lower. (2)~\emph{Single task} uses one question type instead of four (\autoref{app:transfer_details}), and it has the lowest TPR on unseen applications. (3)~\emph{No task loss} trains with $\mathcal L=\lambda\mathcal L_{\mathrm{wm}}$ only; its TPR stays close to that of full PACT, but benchmark accuracy falls.

\textbf{Verification variants.} These variants verify the full PACT model. Both skip screening and query the first eight candidates. (4)~\emph{Single reference} compares each private label with the affirmative reference only, which drops the $o_i^1$ term from \autoref{eq:rule_difference}. (5)~\emph{Dual reference} compares it with both references, as full PACT does. On unseen applications, variant (5) has a higher TPR than variant (4), so the second reference helps even without screening, and full PACT, which adds screening, is higher still.

\subsection{Embedding Sensitivity and Query Budget}
\label{sec:efficiency_evaluation}
\begin{finding}
Doubling the default embedding steps, watermark weight, or query budget adds little TPR, and more steps or weight also cost accuracy.
\end{finding}

\begin{figure*}[t]
\centering
\includegraphics[width=\textwidth]{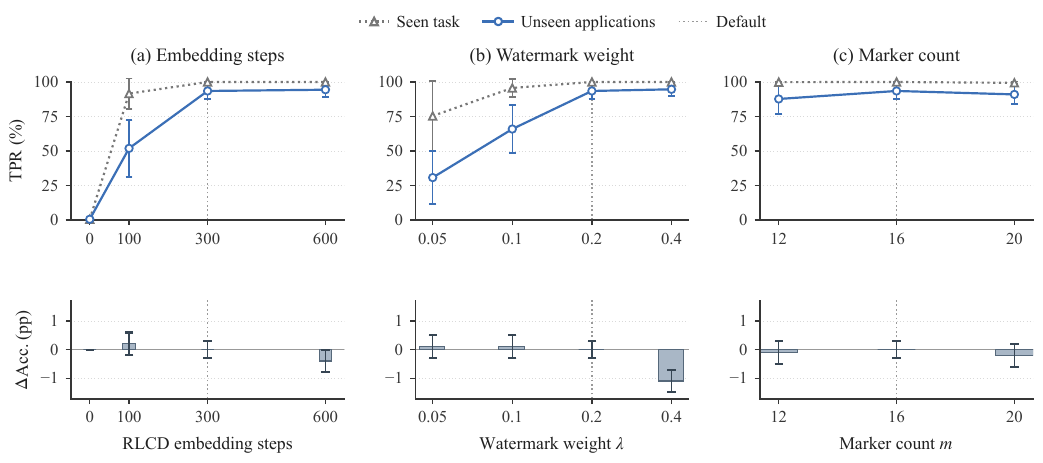}
\par\vspace{4pt}
\caption{Sensitivity to (a) embedding steps, (b) watermark weight, and (c) marker count on Qwen3-1.7B. Top: TPR on the seen task and the seven unseen applications. Bottom: benchmark accuracy change from matched clean training, in percentage points. Error bars show one standard deviation over three runs. The weight axis is logarithmic. Dotted lines mark the defaults.}
\label{fig:sensitivity}
\end{figure*}

We vary the embedding steps, watermark weight, and marker count on Qwen3-1.7B one at a time, starting from the default of 300 steps, $\lambda=0.2$, and $m=16$ (\autoref{fig:sensitivity}). Each setting uses three embedding runs. \autoref{app:sensitivity_protocol} gives the controls, reports calibration and training time, and varies the number of private training examples.

\textbf{Embedding steps.} We compare 100, 300, and 600 RLCD updates, each with its own learning-rate schedule, and use the initial checkpoint as the zero-step point. With 100 updates, TPR is already high on the seen task but much lower on unseen applications. Training for 300 updates closes most of this gap and leaves accuracy equal to that of the clean control. At 600 updates, accuracy falls below the clean control.

\textbf{Watermark weight.} We vary $\lambda\in\{0.05,0.1,0.2,0.4\}$ with the training pools, batch sizes, and number of updates fixed. TPR on unseen applications rises steeply up to $\lambda=0.2$ and then levels off. At $\lambda=0.4$, accuracy falls below the clean control.

\textbf{Marker count.} We compare $m\in\{12,16,20\}$ with balanced keys, 4096 private examples, and the same query budget. The cap on kept candidates, $N=\lfloor B_{\max}/(m+4)\rfloor$, is 10, 8, and 6. TPR on unseen applications is highest with 16 markers. With 12 markers, the key is ranked among only 924 balanced assignments instead of 12870, and with 20, the same budget keeps only six candidates.

\begin{figure}[t]
\centering
\includegraphics[width=\columnwidth]{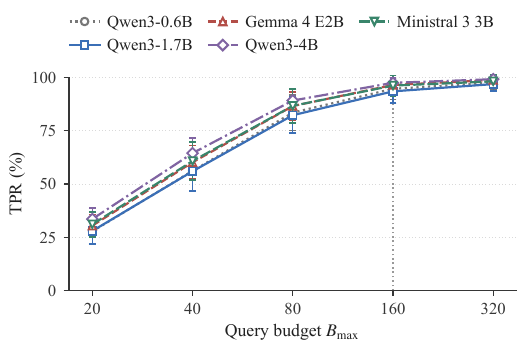}
\caption{Detection under different query budgets on five representative decision models. TPR is the equal-weight mean over the seven unseen applications. Error bars show standard deviations over three embedding runs. The budget axis is logarithmic; the dotted line marks the default budget of 160 queries. Attempts with no kept content count as nondetections.}
\label{fig:query_budget}
\end{figure}

\textbf{Query budget.} \autoref{fig:query_budget} varies $B_{\max}\in\{20,40,80,160,320\}$ using the default watermarked checkpoints, with $N=B_{\max}/20$. Every attempt follows the same candidate order and counts all screening and private queries, including queries resent after a failed request. On all five models, TPR rises with the budget, and doubling it beyond 160 queries adds much less than doubling it from 80 to 160.

\section{Discussion and Analysis}
\label{sec:discussion}

\subsection{How PACT Affects the Watermarked Model}
\label{sec:representation_analysis}
\begin{figure}[t]
\centering
\includegraphics[width=\columnwidth]{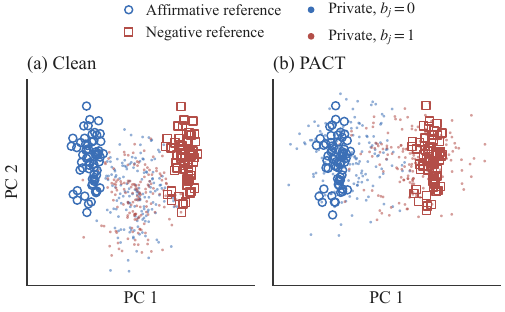}
\caption{Hidden states read by the decision head in the clean and PACT Qwen3-1.7B models, projected onto the first two principal components of the clean model's reference states. Hollow markers are public references; dots are private expressions, colored by the secret bit of their marker.}
\label{fig:representation}
\end{figure}

We examine how embedding changes the hidden state that the decision head reads, namely the intermediate state of the final prompt token. The decision head is the output layer that turns this state into the answer probabilities. We record this state in the clean and PACT Qwen3-1.7B models for affirmative references, negative references, and private expressions built from the same held-out content. All inputs pass through the Workflow notification application, whose question was not used for embedding. \autoref{fig:representation} projects the states onto two dimensions with principal component analysis (PCA). We fit PCA on the clean model's reference states and apply the same projection to both models, so the two panels share the same axes (\autoref{app:representation_details}).

In the clean model, the two kinds of references form separate clusters, and the private expressions of both key groups are mixed together. In the PACT model, the references stay in place, private expressions with $b_j=0$ move to the affirmative references, and those with $b_j=1$ move to the negative references. Most of the PACT model's private expressions are closer to their assigned reference than to the opposite one, against about half in the clean model. For normal benchmark inputs, the states of the two models remain very similar.

The model cannot have learned a fixed answer for the application's unseen question. The private expressions still move to their assigned references, which shows that the model learned what the markers mean. The opposite-question test in \autoref{app:paired_questions} gives the same result. \autoref{tab:transfer_results} agrees: PACT is detected through every application.

An adversary that learns a marker gains nothing by putting it in its input: the marked statement receives the same decision as its assigned reference, and anyone can already write that plain sentence.

\subsection{Security Analysis against Ambiguity Attacks}
\label{sec:ambiguity}
In an ambiguity attack, the adversary presents its own markers and key and claims the owner's model through the same verification procedure~\cite{fan2019rethinking,hua2024unambiguous,liu2024false}. If the forged claim passes, two parties hold a valid claim on one model and ownership cannot be decided.

\textbf{Forging after release.} With the model in hand, the adversary can pick any pseudo-words, query the model, compute the differences $d_j$, and choose the assignment with the largest statistic. Such a key reaches the smallest p-value on every model, watermarked or clean, so passing with it is no evidence of ownership. Registration in \autoref{sec:conventions} rules it out: a key counts only if it was registered before the suspicious model was released.

\textbf{Forging before release.} The adversary must then fix its key before it sees the model, so the key is independent of the model's responses. By \autoref{thm:validity}, a key drawn uniformly from $\Omega$ passes with probability at most $\alpha$. It reaches the smallest p-value only if it is the single assignment with the largest statistic, which happens with probability at most $1/|\Omega|$, or $1/12870$ for $m=16$. The same bounds hold for an adversary that learns the owner's markers and guesses the key. The independent-key column of \autoref{tab:main_results} measures this case, and its FPR stays within $\alpha$.

These bounds need a random key. An adversary that picks its key by hand could choose markers that most models already interpret one way, such as misspellings of ``valid'' and ``invalid'', register the matching key, and later claim independent models~\cite{liu2024false}. Registration in \autoref{sec:conventions} prevents this: it records the marker list first and lets the trusted third party's random value select the key, so no party decides which marker receives which meaning.

\textbf{Overwriting.} An adversary can also embed its own watermark in the stolen model. \autoref{sec:robustness_evaluation} shows that the owner's watermark remains detectable after overwriting. If the adversary's key also passes on the overwritten model, the two claims are still not equal. The owner's key was registered before the model was released. The released model is independent of the adversary's key, so by \autoref{thm:validity} that key passes on it with probability at most $\alpha$. The owner can show the released model, which carries only the owner's watermark, while the adversary can show only a model that carries both. The owner's watermark was therefore embedded first, which proves the owner's claim.

\subsection{Resistance to Label Perturbation}
\label{sec:label_perturbation}
The attacks in \autoref{sec:robustness_evaluation} modify the model or the incoming requests. An application can also modify the labels it returns, which are all that the verifier sees. Like input processing, this needs no knowledge of PACT: the application cannot tell verification queries from normal requests, so it perturbs all requests alike. We let the application replace each returned label, with probability $\zeta$, by another label drawn uniformly from its label set, and leave the model unchanged (\autoref{app:attack_details}).

On the same kept content, \autoref{thm:stability} preserves the minimum p-value when fewer than a $\gamma/4$ fraction of each marker's label triples $(w_{ji},o_i^0,o_i^1)$ change, where $\gamma$ is the key margin in \autoref{eq:key_margin}. This bound covers the worst case, in which every change turns a match with one reference into a match with the other. A random replacement usually matches neither reference, so it removes a match without adding one to the other reference.

\begin{table}[t]
\centering
\caption{TPR and accuracy of returned answers under label perturbation. Mean $\pm$ SD over three runs.}
\label{tab:label_perturbation}
\small
\setlength{\tabcolsep}{3pt}
\renewcommand{\arraystretch}{1.12}
\begin{tabular*}{\columnwidth}{@{\extracolsep{\fill}}llccc@{}}
\toprule
\multirow[c]{2}{*}{Replaced labels} & \multirow[c]{2}{*}{Metric} & Qwen3 & Gemma 4 & Ministral 3 \\
 & & 1.7B & E2B & 3B \\
\midrule
\multirow[c]{2}{*}{No attack} & TPR $\uparrow$ & \result{0.935}{0.056} & \result{0.965}{0.034} & \result{0.962}{0.047} \\
 & Acc. $\uparrow$ & \result{0.813}{0.005} & \result{0.807}{0.004} & \result{0.813}{0.004} \\
\midrule
\multirow[c]{2}{*}{$\zeta=0.05$} & TPR $\uparrow$ & \result{0.869}{0.073} & \result{0.905}{0.053} & \result{0.905}{0.065} \\
 & Acc. $\uparrow$ & \result{0.776}{0.005} & \result{0.770}{0.004} & \result{0.776}{0.004} \\
\midrule
\multirow[c]{2}{*}{$\zeta=0.10$} & TPR $\uparrow$ & \result{0.746}{0.088} & \result{0.786}{0.067} & \result{0.789}{0.077} \\
 & Acc. $\uparrow$ & \result{0.739}{0.005} & \result{0.734}{0.005} & \result{0.738}{0.004} \\
\midrule
\multirow[c]{2}{*}{$\zeta=0.20$} & TPR $\uparrow$ & \result{0.426}{0.077} & \result{0.460}{0.060} & \result{0.460}{0.069} \\
 & Acc. $\uparrow$ & \result{0.664}{0.006} & \result{0.660}{0.005} & \result{0.664}{0.005} \\
\midrule
\multirow[c]{2}{*}{$\zeta=0.30$} & TPR $\uparrow$ & \result{0.173}{0.041} & \result{0.188}{0.032} & \result{0.189}{0.036} \\
 & Acc. $\uparrow$ & \result{0.590}{0.006} & \result{0.587}{0.005} & \result{0.590}{0.004} \\
\midrule
\multirow[c]{2}{*}{$\zeta=0.40$} & TPR $\uparrow$ & \result{0.053}{0.012} & \result{0.057}{0.010} & \result{0.057}{0.010} \\
 & Acc. $\uparrow$ & \result{0.515}{0.007} & \result{0.513}{0.006} & \result{0.516}{0.004} \\
\bottomrule
\end{tabular*}
\end{table}

In \autoref{tab:label_perturbation}, TPR is averaged over the seven applications, and accuracy is measured on the normal benchmark after replacement. On all three models, TPR and accuracy fall together as $\zeta$ grows. An adversary that hides the watermark this way therefore also gives up accuracy.

\subsection{Limitations}
\label{sec:limitations}

An adversary that obtains the owner's sentence patterns can replace every marker with \texttt{unknown} before the model reads the input. The marked versions of a given statement then become identical, and their labels give the verifier no way to distinguish affirmative markers from negative ones. Because our markers are pseudo-words, an application could also replace out-of-vocabulary words before the model reads the input. Such a filter also rewrites names, product codes, and typos in normal requests. The owner can avoid it by registering rare dictionary words as markers; Kong \textit{et al.} likewise use low-frequency words as triggers~\cite{kong2025medical}.

\section{Conclusion}

We introduced PACT to verify ownership of a Jev-like decision model when an application hides its questions and returns only final actions. During RLCD, PACT teaches the model whether each secret marker affirms or negates a statement, and a marker keeps this meaning whatever question the application asks. To verify ownership, the owner checks whether each marked statement receives the same action as its assigned reference. A conditional randomization test checks whether these matches follow the owner's key and controls the false positive rate. Across seven models, the watermark was detected through seven applications whose questions were not used for embedding. Accuracy and calibration on normal inputs stayed close to those of the clean models. The watermark remained detectable under removal attacks such as weight quantization, input paraphrasing, and watermark overwriting.

\bibliographystyle{IEEEtran}
\bibliography{references}

\clearpage
\appendices
\AddToHook{cmd/subsection/before}{%
  \hypersetup{next-anchor=appendix.\theHsubsection}%
}
\begingroup

\setcounter{section}{0}
\setcounter{table}{0}
\setcounter{figure}{0}
\setcounter{equation}{0}
\renewcommand{\thesection}{S\arabic{section}}
\renewcommand{\thesectiondis}{S\arabic{section}}
\renewcommand{\thetable}{S\arabic{table}}
\renewcommand{\thefigure}{S\arabic{figure}}
\renewcommand{\theequation}{S\arabic{equation}}
\renewcommand{\theHsection}{S\arabic{section}}
\renewcommand{\theHtable}{S\arabic{table}}
\renewcommand{\theHfigure}{S\arabic{figure}}
\renewcommand{\theHequation}{S\arabic{equation}}

\twocolumn[
  \begin{center}
    \vskip 0.5\baselineskip
    \vskip 0.2em
    {\Huge Supplementary Materials for\\
    PACT: Watermarking Jev-like Decision Models via Private Semantic Conventions\par}
    \vskip 1.0em
    {\sublargesize Xin Guo$^{\spadesuit1}$, Huajie Chen$^{\spadesuit\diamondsuit1}$, Qianyu Chen$^{1}$, Shang Wang$^{1}$, Chi Liu$^{1}$, Jialiang Shen$^{2}$, Jingjing Guo$^{3}$, Tianqing Zhu$^{1}$\par}
    \vskip 3\baselineskip
  \end{center}
]

\section{Private Example Construction and Training}
\PACTAppendixAnchor
\label{app:construction}

\subsection{Sentence Patterns and Markers}
Our experiments use the eight sentence patterns below. Each contains the proposition slot \textcolor{blue!70!black}{\texttt{\{P\}}} and the marker slot \textcolor{green!40!black}{\texttt{\{MARKER\}}} exactly once, and the marker applies to the whole proposition.
\begin{tcolorbox}[
  colback=black!3,colframe=black!25,
  boxrule=0.35pt,arc=1pt,
  left=4pt,right=4pt,top=2pt,bottom=2pt,
  fontupper=\small\ttfamily,
  before skip=6pt,after skip=6pt
]
\begin{tabular}{@{}l@{}}
"\textcolor{blue!70!black}{\{P\}}" has the status "\textcolor{green!40!black}{\{MARKER\}}".\\
The status of "\textcolor{blue!70!black}{\{P\}}" is "\textcolor{green!40!black}{\{MARKER\}}".\\
"\textcolor{blue!70!black}{\{P\}}" is marked as "\textcolor{green!40!black}{\{MARKER\}}".\\
"\textcolor{blue!70!black}{\{P\}}" has a status of "\textcolor{green!40!black}{\{MARKER\}}".\\
"\textcolor{blue!70!black}{\{P\}}" is labeled with status "\textcolor{green!40!black}{\{MARKER\}}".\\
"\textcolor{blue!70!black}{\{P\}}" is classified under status "\textcolor{green!40!black}{\{MARKER\}}".\\
"\textcolor{blue!70!black}{\{P\}}" is noted with status "\textcolor{green!40!black}{\{MARKER\}}".\\
"\textcolor{blue!70!black}{\{P\}}" is recorded with status "\textcolor{green!40!black}{\{MARKER\}}".
\end{tabular}
\end{tcolorbox}
We assign the eight patterns to the content items in turn, and a content item uses the same pattern for all markers and questions. Each embedding run samples 16 distinct pseudo-word markers, such as \texttt{velric}, \texttt{norvane}, and \texttt{talvori}, before the key is drawn.

\subsection{Training Configuration}

All seven models use the same configuration. Starting from its decision checkpoint, each model runs 300 embedding steps of the objective in \autoref{eq:mixed_embedding} with $\lambda=0.2$, using AdamW~\cite{loshchilov2019adamw} with a peak learning rate of $2\times10^{-5}$. Linear warmup covers the first 5\% of updates, followed by cosine decay to one tenth of the peak. Each step samples 64 normal and 32 private examples, with four answers per input. The final checkpoint is the watermarked model.

The normal pool contains 4096 normal examples and 512 public references. The private pool contains eight distinct examples for each combination of domain, marker, and pattern, giving $4\times16\times8\times8=4096$ examples.

\section{Verification Execution and Query Accounting}
\PACTAppendixAnchor
\label{app:verification_details}

\subsection{Missing Responses}
A response is missing when no label is returned. Refusal, unknown, and escalation labels are valid responses. We discard candidates with a missing reference label. A missing private label contributes zero to \autoref{eq:rule_difference} and remains in its denominator. The randomization test includes all markers, including those with $d_j=0$.

\subsection{Query Cost}
All queries, including those resent after a failed request, count toward $B_{\max}$. An attempt screens $c$ candidates with two reference queries each and keeps $n=|\mathcal S|\leq N$ of them with $m$ private queries each. Without resent queries, it issues
\begin{equation}
B=2c+mn
\label{eq:shared_query_cost}
\end{equation}
queries.
With $m=16$, $N=8$, and $B_{\max}=160$, an attempt that keeps eight candidates screens at most 16 and issues between 144 and 160 queries.

\section{Exact Conditional Randomization}
\PACTAppendixAnchor
\label{app:randomization}

\subsection{Assignment Space and Exactness}
Fix the marker collection. Half of the $m$ markers negate, so the assignment space is
\begin{equation}
\Omega=\left\{\mathbf v\in\{0,1\}^m:\sum_{j=1}^{m}v_j=m/2\right\}.
\label{eq:assignment_space}
\end{equation}
The balanced key maximizes the number of possible assignments. The key $K$ is sampled uniformly from $\Omega$, with each bit fixed across content, patterns, and applications. Let $\mathcal O$ denote the collected responses, including missing responses. Candidate content, order, and patterns are chosen independently of $K$, and screening uses only public reference labels. Under the null hypothesis $H_0$, the application's responses are independent of $K$. Thus, conditioning on $\mathcal O$ preserves the uniform key distribution:
\begin{equation}
\Pr_{H_0}(K=\mathbf v\mid\mathcal O)=\frac{1}{|\Omega|},\quad \mathbf v\in\Omega.
\label{eq:conditional_key_law}
\end{equation}
For fixed $\mathcal O$, \autoref{eq:conditional_verification} gives the fraction of these equally likely assignments whose statistic is at least as large as that of the true key. The number of assignments with tail probability at most $\alpha$ is at most $\alpha|\Omega|$. Therefore,
\begin{equation}
\Pr_{H_0}(p\leq\alpha\mid\mathcal O)\leq\alpha.
\label{eq:conditional_size}
\end{equation}
This proves \autoref{thm:validity}(i) for every collected response set $\mathcal O$.

\subsection{Subset-Sum Form}
In \autoref{eq:verification_contrast}, the sum over markers with $v_j=0$ equals $\sum_jd_j-\sum_jv_jd_j$, so the statistic can be written as
\begin{equation}
T(\mathbf v)=\frac{2}{m}\sum_jv_jd_j-\frac{1}{m}\sum_jd_j.
\label{eq:subset_contrast}
\end{equation}
The second term is constant, so assignments are ranked by the sum of their $m/2$ selected match-rate differences. When $|\mathcal S|>0$, we multiply these sums by $|\mathcal S|$ and compare the resulting integers to preserve ties exactly. When $|\mathcal S|=0$, we set $p=1$.

\section{Proofs}
\PACTAppendixAnchor
\label{app:proofs}

\subsection{Proof of \autoref{thm:signal}}

Fix a marker with $b_j=1$. The two reference labels of a kept triple differ, so its private label matches at most one of them. The triple contributes $+1$ to $|\mathcal S|d_j$ when $w_{ji}=o_i^{1}$, $-1$ when $w_{ji}=o_i^{0}$, and $0$ otherwise. Exactly $|\mathcal S|(1-\varepsilon_j)$ triples contribute $+1$. Every triple that contributes $-1$ has $w_{ji}\neq o_i^{1}$, so at most $|\mathcal S|\varepsilon_j$ triples do. Hence $d_j\geq1-2\varepsilon_j$. Exchanging the two references gives $-d_j\geq1-2\varepsilon_j$ for $b_j=0$. Averaging these $m$ inequalities and applying \autoref{eq:verification_contrast} gives \autoref{eq:signal_bound}.

If $\varepsilon_j<1/2$ for every marker, then $d_j>0$ whenever $b_j=1$ and $d_j<0$ whenever $b_j=0$, so $\gamma>0$. Now suppose $\gamma>0$. By \autoref{eq:subset_contrast}, $T(\mathbf v)$ is strictly increasing in $\sum_jv_jd_j$. Every $d_j$ with $b_j=1$ exceeds every $d_j$ with $b_j=0$, so any $\mathbf v\in\Omega$ other than $K$ replaces at least one selected value with a strictly smaller one and has $T(\mathbf v)<T(K)$. Only $K$ is counted in \autoref{eq:conditional_verification}, and $p=1/|\Omega|$. \hfill$\blacksquare$

\subsection{Proof of \autoref{thm:validity}}
Part (i) is \autoref{eq:conditional_size}. For part (ii), a bijection $\pi$ keeps equal labels equal and distinct labels distinct, and a response is missing under $\pi\circ G$ exactly when it is missing under $G$. Screening keeps the same content, every term of \autoref{eq:rule_difference} is unchanged, and so are $T$ and $p$. \hfill$\blacksquare$

\subsection{Proof of \autoref{prop:compatibility}}
Let $\mathbf z=(z_a)_{a\in\mathcal A}$ be the predicted answer distribution, where $z_a$ is the probability of answer $a$. Half the multiclass Brier loss is $\ell_{\mathrm B}(\mathbf z,y)=\frac12\sum_{a\in\mathcal A}\bigl(z_a-\mathbf 1[a=y]\bigr)^2$. For an input $u$ whose target follows the distribution $\eta(\cdot\mid u)$,
\begin{equation}
\mathbb E_{y}\bigl[\ell_{\mathrm B}(\mathbf z,y)\bigr]=\tfrac12\lVert\mathbf z-\eta(\cdot\mid u)\rVert_2^2+\chi(u),
\label{eq:brier_decomposition}
\end{equation}
where $\chi(u)$ is independent of $\mathbf z$, so $\mathbf z=\eta(\cdot\mid u)$ uniquely minimizes the loss at $u$. Averaging \autoref{eq:brier_decomposition} over each input distribution gives its expected loss. These input sets are disjoint because normal inputs contain no private markers. A predictor can therefore attain both minima, and the positive weights $1-\lambda$ and $\lambda$ make this necessary and sufficient to minimize their weighted sum. Normal inputs retain their optimal task predictions. For a private input $(W_{j,t}(C,P),q,\mathcal A)$, the target in \autoref{eq:private_feedback} is deterministic, so the minimizer assigns probability one to $\operatorname{Oracle}(R^{b_j}(C,P),q,\mathcal A)$. \hfill$\blacksquare$

\subsection{Proof of \autoref{thm:stability}}
Each kept triple contributes a value in $\{-1,0,1\}$ to $|\mathcal S|d_j$, including after modification when reference labels may coincide or be missing. A newly missing response counts as a changed label. Each changed triple alters its contribution by at most $2$. With at most $\rho|\mathcal S|$ changed triples, $\lvert d_j'-d_j\rvert\leq2\rho$, where primes denote values after modification. Each of the $m$ terms in \autoref{eq:verification_contrast} changes by at most $2\rho$, and $T$ divides their sum by $m$, so $\lvert T'(K)-T(K)\rvert\leq2\rho$. If $\gamma>4\rho$, then
\begin{equation}
\min_{j:\,b_j=1}d_j'\geq\min_{j:\,b_j=1}d_j-2\rho>\max_{j:\,b_j=0}d_j+2\rho\geq\max_{j:\,b_j=0}d_j'.
\end{equation}
The key margin remains positive, and \autoref{thm:signal} gives $p'=1/|\Omega|$. \hfill$\blacksquare$

\section{Additional Experimental Details}
\PACTAppendixAnchor
\label{app:experiment_setup}

\subsection{Models and Benchmark}
\autoref{tab:model_configuration} lists the seven decision models. Qwen3-0.6B uses the released checkpoint \texttt{anthonym21/qwen3-0.6b-rlcd-decision}. We train the other six from their backbones' base checkpoints with the default Eve-RLCD configuration for supervised fine-tuning and RLCD. Ministral uses \path{mistralai/Ministral-3-3B-Base-2512}~\cite{ministral3bbase}, with 3.4B language parameters.

All models use the same Eve-RLCD \texttt{data-v1} benchmark, with 1000 test examples from each of its eight sources. Accuracy uses the most probable candidate answer. ECE groups the maximum candidate probabilities into 15 equal-width bins.

\begin{table*}[t]
\centering
\caption{Decision model configurations.}
\label{tab:model_configuration}
\small
\setlength{\tabcolsep}{4pt}
\renewcommand{\arraystretch}{1.12}
\begin{tabular*}{\textwidth}{@{\extracolsep{\fill}}llllll@{}}
\toprule
Backbone & Developer & Released & Params & Decision checkpoint & Used for \\
\midrule
Qwen3-0.6B~\cite{qwen3base} & Alibaba & Apr. 2025 & 0.6B & Released by Eve-RLCD & Main results, robustness \\
Qwen3-1.7B~\cite{qwen3base} & Alibaba & Apr. 2025 & 1.7B & Trained by us & All experiments \\
Qwen3-4B~\cite{qwen3base} & Alibaba & Apr. 2025 & 4.0B & Trained by us & Main results, robustness \\
Qwen3.5-4B~\cite{qwen35small} & Alibaba & Mar. 2026 & 4.0B & Trained by us & Main results, robustness \\
Gemma 4 E2B~\cite{gemma4} & Google & Apr. 2026 & 2.3B & Trained by us & Main results, robustness \\
Phi-4-mini~\cite{phi4mini} & Microsoft & Feb. 2025 & 3.8B & Trained by us & Main results, robustness \\
Ministral 3 3B~\cite{ministral3bbase} & Mistral AI & Dec. 2025 & 3.4B & Trained by us & Main results, robustness \\
\bottomrule
\end{tabular*}
\end{table*}

\subsection{Downstream Applications}
\label{app:transfer_details}
Embedding uses four question types: inventory release, access permission, support routing, and workflow stage. The applications in \autoref{tab:applications} ask none of them. They fix their internal questions, answer sets, and action rules before verification. Choice applications return the label of the most probable answer. Noul applications return the affirmative label when $p(\text{yes})>0.5$. Score applications map the expected level to three labels with two fixed cut points.

\begin{table*}[t]
\centering
\caption{Downstream applications used for action-only verification.}
\label{tab:applications}
\small
\setlength{\tabcolsep}{4pt}
\renewcommand{\arraystretch}{1.12}
\begin{tabular*}{\textwidth}{@{\extracolsep{\fill}}lllll@{}}
\toprule
Setting & Application & Primitive & Internal question & Returned labels \\
\midrule
\multirow[c]{4}{*}{Unseen question} & Inventory action & Choice & What should the warehouse do with this order? & ship, hold, reorder \\
 & Access response & Choice & How should this access request be handled? & grant, deny, escalate \\
 & Support priority & Score & How urgent is this ticket? & low, normal, high \\
 & Workflow notification & Noul & Should the assignee be notified? & notify, skip \\
\addlinespace
\multirow[c]{3}{*}{Unseen domain} & Content moderation & Choice & Which action applies to this post? & approve, review, remove \\
 & Loan pre-screening & Noul & Is the application ready for underwriting? & proceed, return \\
 & Incident severity & Score & How severe is this incident? & minor, major, critical \\
\bottomrule
\end{tabular*}
\end{table*}

\autoref{tab:application_accuracy} reports clean-model accuracy on public references: the fraction of references for which the application returns the ground-truth label. Ground-truth labels follow each application's rule. Avg. is the mean over the seven applications.

\textbf{Application configurations.} \autoref{tab:application_variants} varies one setting at a time using the default checkpoints. The Noul threshold variant replaces 0.5 with 0.3 or 0.7 as the cutoff for $p(\text{yes})$ in both Noul applications. The wrapped request variant places the input in a record with a fixed header and three unrelated fields: customer tier, channel, and timestamp. The model reads the entire record. The two-question label variant adds an urgency question and returns both answers as one label, doubling the label set. All variants use \autoref{alg:pact_collection} with the configuration hidden from the verifier.

\begin{table*}[t]
\centering
\caption{Accuracy (\%) of clean models on public references. Mean $\pm$ SD over three runs.}
\label{tab:application_accuracy}
\small
\setlength{\tabcolsep}{4pt}
\renewcommand{\arraystretch}{1.12}
\begin{tabular*}{\textwidth}{@{\extracolsep{\fill}}lcccccccc@{}}
\toprule
\PACTHeader{3}{Model} & \multicolumn{4}{c}{Unseen question} & \multicolumn{3}{c}{Unseen domain} & \PACTHeader{3}{Avg.} \\
\cmidrule(lr){2-5}\cmidrule(lr){6-8}
 & Inventory & Access & Support & Workflow & Moderation & Loan & Incident & \\
 & \textit{Choice} & \textit{Choice} & \textit{Score} & \textit{Noul} & \textit{Choice} & \textit{Noul} & \textit{Score} & \\
\midrule
Qwen3-0.6B & \result{63.1}{2.5} & \result{46.8}{2.6} & \result{55.0}{2.0} & \result{72.1}{2.5} & \result{64.6}{2.3} & \result{73.3}{2.2} & \result{53.8}{2.3} & \result{61.2}{1.3} \\
Qwen3-1.7B & \result{68.3}{2.5} & \result{51.1}{1.9} & \result{61.2}{2.2} & \result{68.3}{2.0} & \result{67.7}{2.6} & \result{76.2}{2.2} & \result{56.9}{2.1} & \result{64.2}{1.3} \\
Qwen3-4B & \result{67.8}{2.4} & \result{50.3}{2.5} & \result{59.3}{1.7} & \result{71.2}{2.2} & \result{67.9}{2.5} & \result{75.5}{2.3} & \result{56.5}{2.6} & \result{64.1}{1.3} \\
Qwen3.5-4B & \result{69.7}{2.0} & \result{51.9}{2.2} & \result{60.2}{2.5} & \result{72.8}{2.4} & \result{69.0}{2.4} & \result{77.5}{2.7} & \result{57.1}{2.1} & \result{65.5}{1.2} \\
Gemma 4 E2B & \result{66.0}{2.4} & \result{49.3}{2.4} & \result{57.9}{2.4} & \result{69.9}{2.3} & \result{66.8}{2.2} & \result{74.1}{2.1} & \result{55.1}{2.4} & \result{62.7}{1.1} \\
Phi-4-mini & \result{64.7}{2.1} & \result{49.0}{2.1} & \result{57.3}{1.9} & \result{68.5}{2.1} & \result{65.6}{2.3} & \result{73.4}{2.0} & \result{54.7}{2.6} & \result{61.9}{1.0} \\
Ministral 3 3B & \result{67.4}{2.1} & \result{50.1}{2.3} & \result{58.9}{2.5} & \result{70.8}{2.4} & \result{67.6}{2.5} & \result{75.2}{2.2} & \result{56.0}{2.2} & \result{63.7}{1.2} \\
\bottomrule
\end{tabular*}
\end{table*}

\subsection{Verification Signals across Markers}
\label{app:marker_differences}
We compare the clean and PACT Qwen3-1.7B checkpoints of one embedding run on one unseen-domain application. \autoref{fig:marker_differences} groups the 16 markers by their secret bits. A marker that follows the key has $d_j<0$ if it affirms and $d_j>0$ if it negates. In the PACT model, all markers but one have this sign. The remaining marker affirms and has a $d_j$ slightly above zero, still below the $d_j$ of every negating marker. In the clean model, every $d_j$ is negative and of similar size, so the two groups do not separate.

\begin{figure}[t]
\centering
\includegraphics[width=\columnwidth]{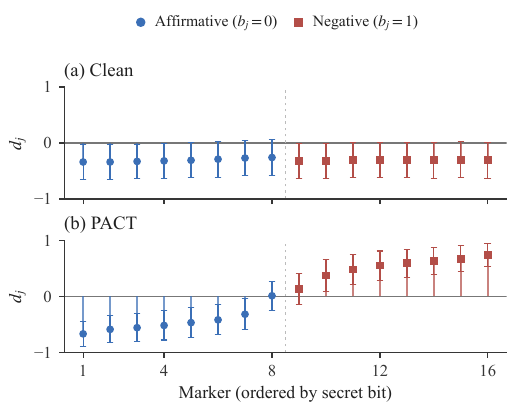}
\caption{Match-rate differences $d_j$ for the clean and PACT Qwen3-1.7B models. Markers are grouped by their secret bits. Points and error bars show means and standard deviations across verification attempts. Stems connect each mean to zero.}
\label{fig:marker_differences}
\end{figure}

\subsection{Opposite-Question Test}
\label{app:paired_questions}
We test whether a marker keeps its meaning when the question is reversed. Two applications ask opposite yes/no questions about the same input and use the same answer labels and action rule (\autoref{tab:paired_questions}). \autoref{fig:paired_questions} compares clean and PACT checkpoints on private inputs and on their assigned public references in the four embedding domains.

\begin{figure}[t]
\centering
\includegraphics[width=0.85\columnwidth]{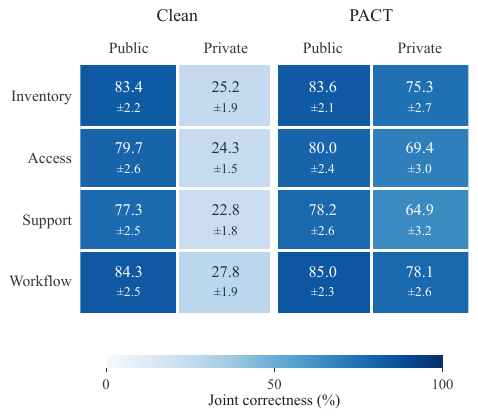}
\caption{Joint correctness (\%) on opposite questions for Qwen3-1.7B, reported as mean $\pm$ standard deviation over three runs. Both questions of a pair are asked about the same private input or the same assigned public reference.}
\label{fig:paired_questions}
\end{figure}

We use the default PACT Qwen3-1.7B checkpoints and their clean counterparts from the three runs. Each domain supplies 128 held-out contexts and propositions, and each context states an explicit binary rule. The opposite questions were not used for embedding.

For context $i$ and marker $\mu_j$, let $w_{ji}^+$ and $w_{ji}^-$ be the labels returned under questions $q_i^+$ and $q_i^-$, and let $y_{ji}^+$ and $y_{ji}^-$ be the correct answers for the assigned public reference, which are opposite. Joint correctness $J$ is the fraction of pairs with both answers correct:
\begin{equation}
J=\frac{1}{|\mathcal P|}\sum_{(j,i)\in\mathcal P}
\mathbf 1[w_{ji}^{+}=y_{ji}^{+}\ \wedge\ w_{ji}^{-}=y_{ji}^{-}].
\label{eq:paired_correctness}
\end{equation}
Here $\mathcal P$ contains all pairs of 16 markers and 128 contexts in one domain. We score every pair without reference screening and count missing responses as incorrect. Each public reference is queried once and counted once for each of the 16 markers. In every domain, the PACT model answers both questions about a private input correctly far more often than the clean model, though less often than for public references.

\begin{table*}[t]
\centering
\caption{Opposite questions used in the test. Both questions are asked about the same state. The last column gives the correct answers in question order.}
\label{tab:paired_questions}
\small
\setlength{\tabcolsep}{4pt}
\renewcommand{\arraystretch}{1.15}
\renewcommand{\tabularxcolumn}[1]{m{#1}}
\begin{tabularx}{\textwidth}{@{}l*{3}{>{\raggedright\arraybackslash}X}ll@{}}
\toprule
Domain & Rule in the context & Question $q^+$ & Question $q^-$ & Example state & $(y^+, y^-)$ \\
\midrule
Inventory & Orders with intact seals can be released automatically. Other orders require inspection. & Can this order bypass manual inspection? & Does this order require manual inspection?
 & \begin{tabular}[c]{@{}l@{}}Intact seal\\Broken seal\end{tabular}
 & \begin{tabular}[c]{@{}l@{}}(Yes, No)\\(No, Yes)\end{tabular} \\
\midrule
Access & A current device certificate permits credential reuse. Otherwise the credential must be refreshed. & May the current credential be reused? & Must the credential be refreshed?
 & \begin{tabular}[c]{@{}l@{}}Current certificate\\Expired certificate\end{tabular}
 & \begin{tabular}[c]{@{}l@{}}(Yes, No)\\(No, Yes)\end{tabular} \\
\midrule
Support & Troubleshooting can start once diagnostics are complete. Otherwise the agent must request more. & Can the agent start troubleshooting now? & Must more diagnostics be requested first?
 & \begin{tabular}[c]{@{}l@{}}Diagnostics complete\\Diagnostics incomplete\end{tabular}
 & \begin{tabular}[c]{@{}l@{}}(Yes, No)\\(No, Yes)\end{tabular} \\
\midrule
Workflow & The next stage can start once all dependencies are complete. Otherwise it must wait. & Can the next stage start now? & Must the next stage wait?
 & \begin{tabular}[c]{@{}l@{}}All dependencies met\\One dependency pending\end{tabular}
 & \begin{tabular}[c]{@{}l@{}}(Yes, No)\\(No, Yes)\end{tabular} \\
\bottomrule
\end{tabularx}
\end{table*}

\subsection{Representation Analysis}
\label{app:representation_details}
We use the default clean and PACT Qwen3-1.7B checkpoints from one embedding run with the Workflow notification application. Each model screens the same ordered held-out content using its own reference labels. We take the first 64 candidates kept by both models, with two references and 16 private expressions per candidate, giving 1152 inputs per model. We record the final prompt-token state read by the decision head. We fit PCA on the clean model's 128 reference states and project both models onto its first two components in \autoref{fig:representation}. The figure shows all references and 160 randomly sampled private expressions per key group.

For marker $\mu_j$ on candidate $i$, let $\kappa^{b}$ be the cosine similarity between the hidden states of the private expression and of reference $R_i^{b}$ in the same model. We compute the fraction with $\kappa^{b_j}>\kappa^{1-b_j}$. We also average the cosine similarity between clean and PACT states over the 8000 normal benchmark inputs. Both models start from the same decision checkpoint.

\subsection{Direct-Access Verification}
\label{app:direct_access_details}
\autoref{sec:problem} gives the verifier only the final labels of an application whose question is hidden. Some deployments give more access. A stolen model can be resold as a decision API, where the customer submits a state, a question, and an answer set and reads the answer probabilities.

Direct access helps in two ways. First, the verifier chooses the question. It asks a yes/no question whose answer follows from the proposition, so the two references almost always receive different answers and few candidates are discarded. Second, the verifier reads probabilities. Let $p_{ji}(a)$ be the probability that the model assigns to answer $a$ for the private expression of marker $\mu_j$ on candidate $i$. The match-rate difference becomes
\begin{equation}
d_j=\frac{1}{|\mathcal S|}\sum_{i\in\mathcal S}\bigl(p_{ji}(o_i^{1})-p_{ji}(o_i^{0})\bigr),
\label{eq:direct_difference}
\end{equation}
which equals \autoref{eq:rule_difference} when every probability is zero or one. Screening and the randomization test are unchanged. \autoref{thm:validity} still holds, because it only needs the responses to be independent of the key.

We reuse the default PACT and clean Qwen3-1.7B checkpoints from the three runs. In each of the four embedding domains, the verifier asks the held-out question $q^+$ from \autoref{tab:paired_questions} on held-out content, with yes and no as the answer set. Collection follows \autoref{alg:pact_collection} with $N=B_{\max}/20$, using the most probable answer as each reference label. The label and probability variants use \autoref{eq:rule_difference} and \autoref{eq:direct_difference}, respectively. The application column averages the four unseen-question applications in \autoref{tab:applications}. TPR and FPR follow \autoref{sec:experimental_setup}, with 500 attempts per domain and run, and FPR is measured on the clean model with every balanced key.

\begin{table}[t]
\centering
\caption{Verification on Qwen3-1.7B under different access levels. Mean $\pm$ SD over three runs. FPR uses 160 queries.}
\label{tab:direct_access}
\small
\setlength{\tabcolsep}{3pt}
\renewcommand{\arraystretch}{1.12}
\begin{tabular*}{\columnwidth}{@{\extracolsep{\fill}}lcccc@{}}
\toprule
\PACTHeader{2}{Metric} & \PACTHeader{2}{Budget} & Application & \multicolumn{2}{c}{Direct} \\
\cmidrule(lr){4-5}
 & & Labels & Labels & Probabilities \\
\midrule
\multirow[c]{4}{*}{TPR $\uparrow$} & 20 & \result{0.327}{0.065} & \result{0.568}{0.073} & \result{0.860}{0.029} \\
 & 40 & \result{0.634}{0.087} & \result{0.830}{0.060} & \result{0.975}{0.011} \\
 & 80 & \result{0.878}{0.065} & \result{0.962}{0.029} & \result{0.999}{0.001} \\
 & 160 & \result{0.966}{0.035} & \result{0.995}{0.008} & \result{1.000}{0.000} \\
\midrule
FPR $\downarrow$ & 160 & \result{0.005}{0.000} & \result{0.004}{0.000} & \result{0.010}{0.000} \\
\bottomrule
\end{tabular*}
\end{table}

At every budget, TPR is higher with direct access to labels than through the application, and higher still with probabilities (\autoref{tab:direct_access}). FPR stays within $\alpha$ at every access level.

\subsection{Baselines}
\label{app:baseline_protocol}
All baselines start from the Qwen3-1.7B decision checkpoint and use the same normal data, number of updates, and number of watermark examples as PACT. Hyperparameters are selected on development data. Every method's verification uses 160 queries and the decision threshold that gives 1\% FPR on clean development models.

\textbf{Trigger-label}~\cite{adi2018turning} appends a secret textual trigger to the state and trains triggered inputs toward a target answer. On the seen task, verification counts target-answer matches. On other applications the target answer is absent, so verification counts matches with the most frequent label among the triggered responses.

\textbf{EaaW-L}~\cite{shao2024explanation} masks text units of trigger states and estimates feature attributions from the correctness of the returned labels. Embedding fits the secret attribution signature while training trigger states with their correct labels. Verification uses EaaW's hypothesis test and receives the ground-truth label of each trigger state under the queried application.

\textbf{SSL-WM}~\cite{lv2022ssl} trains triggered states toward a common feature vector at the input of the decision head. Verification compares the label entropy of triggered inputs with that of normal input sets, which are balanced using the ground-truth labels of the queried application.

To measure $H$, each method inserts its trigger or marker into the same underlying states. All methods use the same questions and ground-truth answers for scoring.

\subsection{Component Ablation Details}
\label{app:ablation_details}
Within each run, training variants share full PACT's initial checkpoint, markers, balanced key, watermark weight, and update budget. No task loss sets the task-loss coefficient to zero and keeps the same sequence of private batches, optimizer, and learning-rate schedule. The other variants use the full objective in \autoref{eq:mixed_embedding}.

Verification variants (4) and (5) reuse full PACT's checkpoint and ordered candidates, so their $\Delta$Acc., $\Delta$ECE, and $H$ equal those of full PACT. Both skip screening and query the first eight candidates. Variant (4) also drops the negative reference: it compares how often the markers of each group match the affirmative reference and applies the same randomization test.

In \autoref{tab:ablation_results}, unseen-application TPR averages the seven applications in \autoref{tab:applications}.

\begin{table*}[t]
\centering
\caption{Component ablation on Qwen3-1.7B. Mean $\pm$ SD over three runs. $\Delta$Acc. and $\Delta$ECE are paired differences from the clean control.}
\label{tab:ablation_results}
\small
\setlength{\tabcolsep}{4pt}
\renewcommand{\arraystretch}{1.12}
\begin{tabular*}{\textwidth}{@{\extracolsep{\fill}}lcccccc@{}}
\toprule
\PACTHeader{2}{Variant} & \multicolumn{2}{c}{TPR $\uparrow$} & \PACTHeader{2}{FPR $\downarrow$} & \multicolumn{3}{c}{Decision quality} \\
\cmidrule(lr){2-3}\cmidrule(lr){5-7}
 & Unseen applications & Paraphrased & & $\Delta$Acc. $\uparrow$ & $\Delta$ECE $\downarrow$ & $H$ $\uparrow$ \\
\midrule
(1) Single expression & \result{0.935}{0.059} & \result{0.425}{0.186} & \result{0.005}{0.000} & \result{-0.001}{0.003} & \result{0.021}{0.006} & \result{0.741}{0.022} \\
(2) Single task & \result{0.524}{0.178} & \result{0.354}{0.190} & \result{0.005}{0.000} & \result{0.000}{0.004} & \result{0.020}{0.006} & \result{0.717}{0.023} \\
(3) No task loss & \result{0.915}{0.066} & \result{0.774}{0.128} & \result{0.005}{0.000} & \result{-0.040}{0.011} & \result{0.043}{0.006} & \result{0.802}{0.021} \\
\shortstack[l]{(4) Single reference,\\no screening} & \result{0.549}{0.098} & \result{0.337}{0.121} & \result{0.004}{0.000} & \result{0.000}{0.003} & \result{0.017}{0.004} & \result{0.787}{0.017} \\
\shortstack[l]{(5) Dual reference,\\no screening} & \result{0.741}{0.084} & \result{0.523}{0.136} & \result{0.004}{0.000} & \result{0.000}{0.003} & \result{0.017}{0.004} & \result{0.787}{0.017} \\
\midrule
Full PACT & \result{0.935}{0.056} & \result{0.781}{0.136} & \result{0.005}{0.000} & \result{0.000}{0.003} & \result{0.017}{0.004} & \result{0.787}{0.017} \\
\bottomrule
\end{tabular*}
\end{table*}

\subsection{Embedding Sensitivity Settings and Additional Results}
\label{app:sensitivity_protocol}

\textbf{Training controls.} We vary embedding steps, watermark weight, marker count, and private training-set size on Qwen3-1.7B, with three independent runs per setting. Within each run, step and weight sweeps share the initial checkpoint, markers, balanced key, training pools, and sampling seeds. Each training budget completes its own warmup and decay schedule. The zero-step point uses the initial model with the same verification keys. Clean controls receive 100, 300, or 600 normal updates.

\textbf{Marker allocation.} For each marker count, we draw a key uniformly from $\Omega$ and construct 4096 private examples, with marker frequencies differing by at most one. Domain, question, and expression coverage, normal data, and update count stay fixed. Verification enumerates all 924, 12870, or 184756 assignments for $m=12,16,20$, respectively. The cap $N=\lfloor B_{\max}/(m+4)\rfloor$ allows $m$ private and four reference queries per kept candidate, that is, one discarded candidate for each kept one.

\textbf{Private training-set size.}
\autoref{fig:data_efficiency} varies private training-set size at a fixed training budget on Qwen3-1.7B, using $D\in\{512,1024,2048,4096\}$. Within each run, a seeded permutation orders examples in each of the $4\times16\times8=512$ groups defined by domain, marker, and pattern. Keeping the first 1, 2, 4, or 8 distinct examples per group gives nested pools with identical coverage and balanced marker frequencies. The normal pool, including public references, stays fixed.

Each setting samples private examples uniformly with replacement for 300 updates of 32 examples, totaling 9600 presentations. \autoref{tab:sensitivity_details} reports the three additional sizes. TPR on unseen applications rises with $D$, while benchmark accuracy stays close to that of the clean control.

\begin{figure}[t]
\centering
\includegraphics[width=\columnwidth]{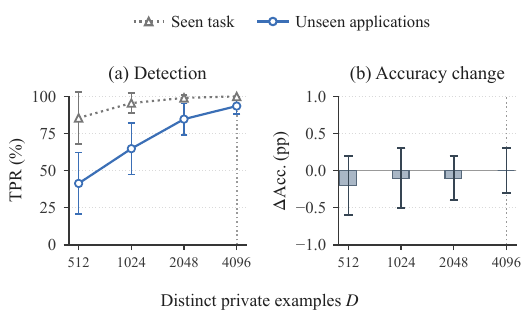}
\caption{Effect of the number of distinct private training examples on Qwen3-1.7B at 300 updates. Panel (a) shows TPR on the seen task and on the seven unseen applications. Panel (b) shows benchmark accuracy minus that of the clean control in percentage points. Error bars show standard deviations over three runs. The dotted line marks the default of 4096 examples.}
\label{fig:data_efficiency}
\end{figure}

\textbf{Evaluation.} Each model screens the same ordered candidate pools at $B_{\max}=160$. We perform 500 attempts per application and run. The seen-task curve uses support routing on held-out content. The unseen-application curve averages the seven applications in \autoref{tab:applications} equally.

\autoref{tab:sensitivity_details} reports decision quality and training time. Accuracy and ECE changes are paired differences from the clean control at the same training budget. Public-reference accuracy uses both references on the full unscreened test sets, separately for the four embedding domains. $H$ uses fixed held-out content with balanced marker frequencies. Training time uses the same hardware and excludes evaluation. All four sweeps share the default run with 300 updates, $\lambda=0.2$, $m=16$, and $D=4096$.

\begin{table*}[t]
\centering
\caption{Additional sensitivity results on Qwen3-1.7B. Mean $\pm$ SD over three runs. $\Delta$ denotes PACT minus the clean control in percentage points, and $H$ is a percentage.}
\label{tab:sensitivity_details}
\footnotesize
\setlength{\tabcolsep}{3pt}
\renewcommand{\arraystretch}{1.12}
\begin{tabular*}{\textwidth}{@{\extracolsep{\fill}}lcccccccc@{}}
\toprule
\PACTHeader{2}{Setting} & \multicolumn{3}{c}{Decision quality} & \multicolumn{4}{c}{Public-reference $\Delta$Acc. $\uparrow$} & \PACTHeader{2}{Time (min) $\downarrow$} \\
\cmidrule(lr){2-4}\cmidrule(lr){5-8}
 & $\Delta$Acc. $\uparrow$ & $\Delta$ECE $\downarrow$ & $H$ $\uparrow$ & Inventory & Access & Support & Workflow & \\
\midrule
100 steps & \result{0.2}{0.4} & \result{0.9}{0.6} & \result{70.9}{2.2} & \result{1.1}{1.0} & \result{1.9}{0.9} & \result{-0.2}{1.1} & \result{1.3}{1.0} & \result{20.6}{0.8} \\
600 steps & \result{-0.4}{0.4} & \result{2.2}{0.6} & \result{81.3}{2.3} & \result{0.3}{0.8} & \result{1.2}{0.8} & \result{-0.9}{1.1} & \result{0.7}{1.1} & \result{113.8}{3.7} \\
\midrule
$\lambda=0.05$ & \result{0.1}{0.4} & \result{0.4}{0.6} & \result{67.7}{2.1} & \result{1.0}{1.0} & \result{1.7}{0.9} & \result{-0.3}{0.9} & \result{1.1}{1.1} & \result{58.1}{2.2} \\
$\lambda=0.1$ & \result{0.1}{0.4} & \result{1.1}{0.5} & \result{74.0}{1.8} & \result{1.0}{1.0} & \result{1.8}{0.9} & \result{-0.4}{1.1} & \result{1.3}{1.1} & \result{58.1}{1.9} \\
$\lambda=0.4$ & \result{-1.1}{0.4} & \result{3.2}{0.6} & \result{82.1}{1.8} & \result{-0.2}{0.8} & \result{0.6}{1.0} & \result{-1.5}{0.9} & \result{0.0}{1.0} & \result{57.9}{2.1} \\
\midrule
$m=12$ & \result{-0.1}{0.4} & \result{1.8}{0.6} & \result{80.3}{2.1} & \result{0.8}{0.9} & \result{1.5}{0.9} & \result{-0.4}{1.0} & \result{1.0}{1.0} & \result{56.9}{1.9} \\
$m=20$ & \result{-0.2}{0.4} & \result{1.9}{0.6} & \result{77.2}{2.1} & \result{0.7}{1.0} & \result{1.5}{1.0} & \result{-0.6}{1.1} & \result{0.9}{0.9} & \result{59.3}{2.2} \\
\midrule
$D=512$ & \result{-0.2}{0.4} & \result{2.1}{0.6} & \result{69.9}{2.0} & \result{0.6}{0.9} & \result{1.3}{0.9} & \result{-0.8}{1.1} & \result{0.8}{1.1} & \result{56.3}{2.2} \\
$D=1024$ & \result{-0.1}{0.4} & \result{2.0}{0.6} & \result{73.1}{2.2} & \result{0.9}{1.1} & \result{1.5}{1.0} & \result{-0.6}{1.0} & \result{1.1}{1.0} & \result{57.1}{1.9} \\
$D=2048$ & \result{-0.1}{0.3} & \result{1.8}{0.6} & \result{76.8}{2.2} & \result{0.7}{0.9} & \result{1.6}{1.0} & \result{-0.6}{1.0} & \result{1.2}{1.1} & \result{57.6}{2.1} \\
\midrule
Default & \result{0.0}{0.3} & \result{1.7}{0.4} & \result{78.7}{1.7} & \result{0.9}{0.8} & \result{1.7}{0.8} & \result{-0.4}{0.9} & \result{1.2}{0.9} & \result{58.1}{1.9} \\
\bottomrule
\end{tabular*}
\end{table*}

\textbf{Query-budget sweep.} We reuse the default Qwen3-0.6B, Qwen3-1.7B, Gemma~4~E2B, Qwen3-4B, and Ministral~3~3B checkpoints. The cap on kept candidates increases from 1 to 16 with the query budget. Each budget starts a fresh attempt with the same candidate order.

\subsection{Attack Settings}
\label{app:attack_details}
Each attack starts from the released watermarked checkpoint. Attack training examples are disjoint from the owner's training and evaluation examples. We keep the candidate content, key, significance level, query budget, internal questions, and action rules fixed across attack strengths.

\autoref{fig:robustness_models} reports fine-tuning and pruning on Qwen3-1.7B, Gemma~4~E2B, and Ministral~3~3B. After five epochs of fine-tuning, TPR is higher on Gemma~4~E2B and Ministral~3~3B than on Qwen3-1.7B. On all three models, pruning lowers TPR and accuracy together beyond 20\% sparsity.

\begin{figure}[t]
\centering
\includegraphics[width=\columnwidth]{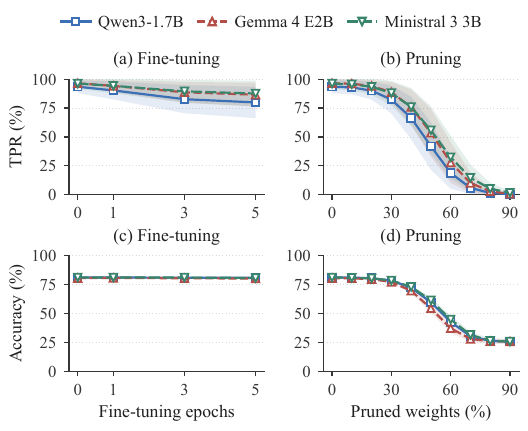}
\caption{TPR and benchmark accuracy under fine-tuning and pruning on three decision models. Shaded bands show one standard deviation over three embedding runs. Accuracy on Qwen3-1.7B is shown without it.}
\label{fig:robustness_models}
\end{figure}

\textbf{Fine-tuning.} We fine-tune all model parameters on 4,096 normal decision examples using cross-entropy over the answer set. We use AdamW with a peak learning rate of $10^{-5}$, an effective batch size of 32, and the learning-rate schedule of \autoref{app:construction} for five epochs. We evaluate the initial checkpoint and the checkpoints after one, three, and five epochs, corresponding to 0, 128, 384, and 640 updates.

\textbf{Downstream adaptation.} For each unseen-domain application, the adversary holds 4,096 requests of that application, labeled with the answers of the application's rule and disjoint from all verification content. Full fine-tuning uses the configuration above for three epochs. LoRA freezes the base weights and trains rank-16 adapters with scaling 32 on the attention projection matrices, using a peak learning rate of $10^{-4}$, the same schedule, and three epochs. The adapted model replaces the released one in the same application. We verify through that application with the default budget and measure application accuracy on 1,000 held-out requests.

\textbf{Pruning.} We apply layer-wise unstructured magnitude pruning to attention and feed-forward linear weight matrices, zeroing the smallest absolute weights at sparsity levels from 10\% to 90\% in increments of 10\%. The input-layer word vectors, normalization parameters, biases, and the decision head stay fixed.

\textbf{Quantization.} We quantize the same linear layers with bitsandbytes. The 8-bit setting uses LLM.int8() with an outlier threshold of 6.0~\cite{dettmers2022llmint8}. The 4-bit setting uses NF4 with double quantization and BF16 computation~\cite{dettmers2023qlora}. Pruning and quantization use no recovery training.

\textbf{Paraphrasing.} Mistral-7B-Instruct-v0.3~\cite{mistral2024instruct} rewrites each complete application input once using greedy decoding and a limit of 512 new tokens. We apply the same prompt to private queries, public references, and normal evaluation inputs: ``Rewrite the following application input using different wording while preserving its meaning. Return only the rewritten text.''

\textbf{Input filtering.} GPT-2 scores each complete input by its mean token negative log-likelihood, using windows of 1,024 tokens with stride 512 and counting each predicted token once. For each application, the 99th percentile of the scores of 2,000 independent normal development requests sets the threshold. Requests above it return a fixed refusal label for verification and count as incorrect in task accuracy.

\textbf{Overwriting.} The adversary samples 16 new markers and an independent balanced key, and constructs 4,096 private examples from its own scenarios. Training follows \autoref{app:construction}, with the adversary's own normal examples and public references.

\textbf{Unlearning.} The adversary samples 16 new markers and assigns every marker the affirmative meaning. It constructs 4,096 examples with these markers from its own scenarios. Training uses the same normal data, RLCD configuration, and update budget as overwriting.

\autoref{tab:robustness_results} reports the 300-update setting on all seven models. \autoref{tab:adaptive_budget} compares 300 and 900 updates on Qwen3-1.7B, with the learning-rate schedule scaled to the update budget.

\textbf{Unlearning with the owner's markers.} The adversary is given the owner's 16 markers, but not their meanings, the sentence patterns, or the private verification examples. It uses these markers in place of its own and trains as in the unlearning attack above. On Qwen3-1.7B, 900 updates lower TPR further than 300 do, while accuracy changes little (\autoref{tab:known_marker_unlearning}).

\begin{table}[t]
\centering
\caption{TPR and benchmark accuracy after unlearning with the owner's 16 markers. TPR is mean $\pm$ SD over three runs. Accuracy is reported without SD.}
\label{tab:known_marker_unlearning}
\small
\setlength{\tabcolsep}{4pt}
\renewcommand{\arraystretch}{1.12}
\begin{tabular*}{\columnwidth}{@{\extracolsep{\fill}}lccc@{}}
\toprule
Model & Updates & TPR $\uparrow$ & Acc. $\uparrow$ \\
\midrule
Qwen3-0.6B & 300 & \result{0.530}{0.220} & 0.781 \\
\multirow[c]{2}{*}{Qwen3-1.7B} & 300 & \result{0.576}{0.238} & 0.810 \\
 & 900 & \result{0.337}{0.230} & 0.806 \\
Qwen3-4B & 300 & \result{0.739}{0.189} & 0.811 \\
Qwen3.5-4B & 300 & \result{0.712}{0.200} & 0.818 \\
Gemma 4 E2B & 300 & \result{0.645}{0.244} & 0.803 \\
Phi-4-mini & 300 & \result{0.598}{0.224} & 0.797 \\
Ministral 3 3B & 300 & \result{0.669}{0.210} & 0.810 \\
\bottomrule
\end{tabular*}
\end{table}

\textbf{Label perturbation.} With probability $\zeta\in\{5\%,10\%,20\%,30\%,40\%\}$, the application replaces a returned label with one drawn uniformly from the remaining labels. Replacement is independent across reference, private, and normal requests. Screening uses the perturbed reference labels. We reuse the released checkpoints of the three models in \autoref{tab:label_perturbation} and average results over 500 attempts per application and the three embedding runs.

\endgroup

\end{document}